\documentclass{article}

\usepackage[utf8]{inputenc}

\usepackage[left=1in,right=1in,top=1in,bottom=1in,includefoot,includehead,headheight=13.6pt]{geometry}

\usepackage[table]{xcolor}
\definecolor{darkolivegreen}{rgb}{0.33, 0.42, 0.18}
\definecolor{celestialblue}{rgb}{0.29, 0.59, 0.82}

\usepackage[colorlinks,
            linkcolor=darkolivegreen,
            citecolor=darkolivegreen,
            urlcolor=darkolivegreen]{hyperref}

\hypersetup{pdftitle={Brain tissue displacement recovery from low-resolution in vivo magnetic resonance elastography}}

\usepackage{amsmath, amsthm, amssymb,subfigure}

\usepackage{mathtools}
\usepackage{graphicx}

\usepackage{setspace}

\newtheorem{theorem}{Theorem}[section]

\newtheorem{remark}[theorem]{Remark}

\theoremstyle{definition}

\numberwithin{equation}{section} %

\newcommand{\cH}{\ensuremath{\mathcal{H}}}
\newcommand{\cK}{\ensuremath{\mathcal{K}}}
\newcommand{\cM}{\ensuremath{\mathcal{M}}}
\newcommand{\cN}{\ensuremath{\mathcal{N}}}
\newcommand{\cP}{\ensuremath{\mathcal{P}}}

\newcommand{\bA}{\ensuremath{\mathbb{A}}}
\newcommand{\bC}{\ensuremath{\mathbb{C}}}
\newcommand{\bI}{\ensuremath{\mathbb{I}}}
\newcommand{\bR}{\ensuremath{\mathbb{R}}}

\def\[{\left[}
\def\]{\right]}
\def\<{\langle}
\def\>{\rangle}
\def\({\left(}
\def\){\right)}
\def\[{\left [}
\def\]{\right]}
\def\({\left(}
\def\){\right)}

\newcommand{\norm}[1]{\Vert #1 \Vert}
\newcommand{\bu}{\boldsymbol{u}}
\DeclareMathOperator*{\argmax}{arg\,max}

\DeclareMathOperator*{\arginf}{arg\,inf}

\newcommand{\eps}{\ensuremath{\varepsilon}}
\usepackage{authblk}

\usepackage{microtype}
\usepackage{adjustbox}
\usepackage{xurl}

\usepackage[percent]{overpic}
\newcommand{\revisedHistogram}{%
  \begin{overpic}[width=\linewidth]{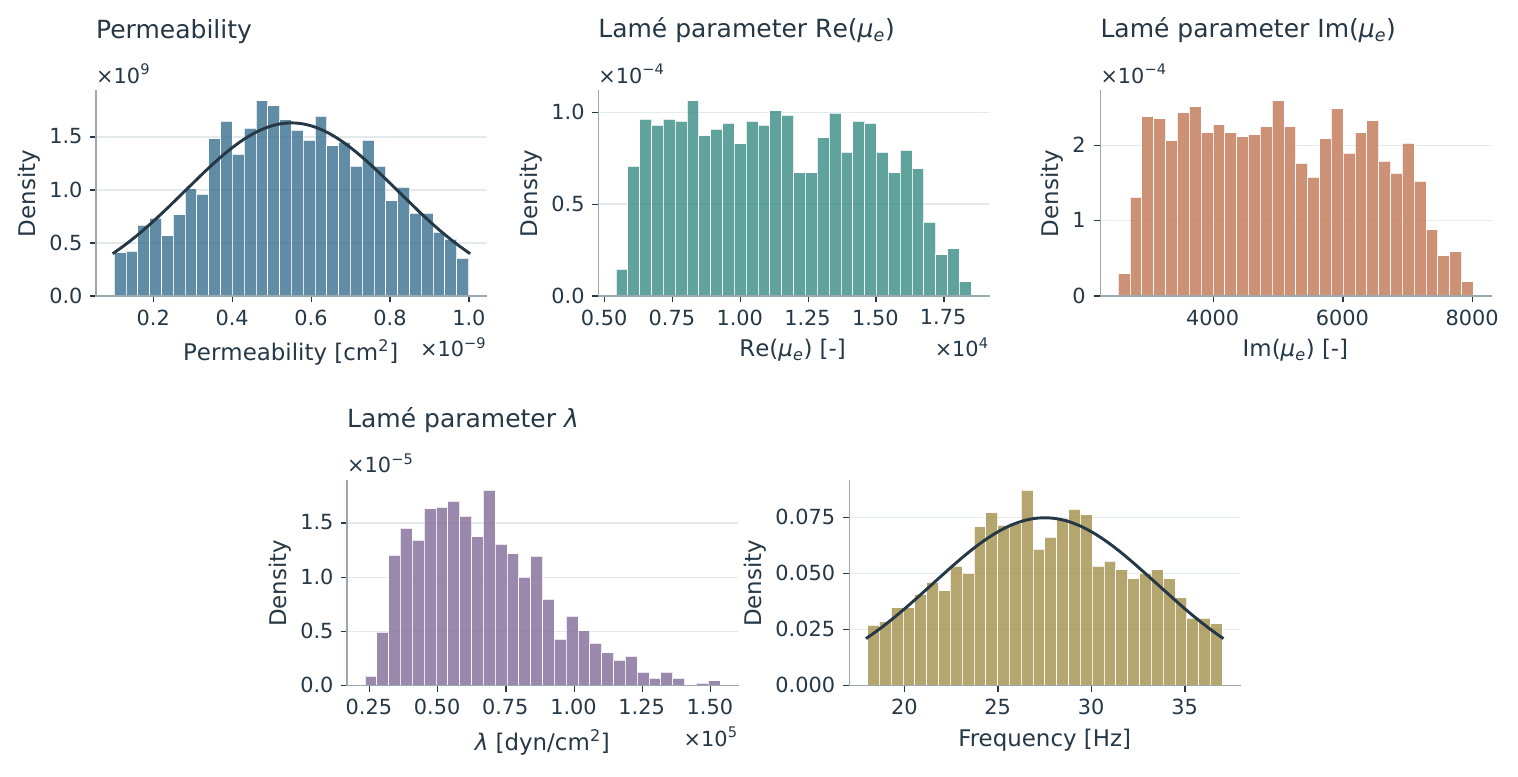}%
    \put(55.5,20.6){\color{white}\rule{.115\linewidth}{.023\linewidth}}%
    \put(61.2,21.6){\makebox(0,0){\scriptsize\sffamily Frequency $\omega$}}%
  \end{overpic}}

\title{Brain tissue displacement recovery from low-resolution in vivo magnetic resonance elastography}
\author[1,7]{Felipe Galarce\footnote{Corresponding author}}
\author[2]{Matias Alvarez}
\author[3]{Alfonso Caiazzo}
\author[4,7]{Hernan Mella}
\author[2]{Joaquin Mura}
\author[5]{Dimitrios C.\ Rodopoulos}
\author[5,8]{Vasileios Vavourakis}
\author[6]{Tom Meyer}
\author[6]{Ingolf Sack}
\affil[1]{School of Civil Engineering. Pontificia Universidad Católica de Valparaíso. Valparaíso, Chile.}
\affil[2]{Departamento de Ingeniería Mecánica. Universidad Técnica Federico Santa Maria. Santiago, Chile.}
\affil[3]{Weierstrass Institut für Angewandte Analysis  und  Stochastik,  Leibniz-Institut  im  Forschungsverbund  Berlin  e.V., Berlin, Germany.}
\affil[4]{School of Electrical Engineering. Pontificia Universidad Católica de Valparaíso. Valparaíso, Chile.}
\affil[5]{In Silico Modelling Group, Department of Mechanical Engineering, University of Cyprus, Nicosia, Cyprus.}
\affil[6]{Department of Radiology, Charité--Universitätsmedizin Berlin,
Campus Charité Mitte, Charitéplatz~1, Berlin, Germany.}
\affil[7]{Center for Interdisciplinary Research in Biomedicine, Biotechnology and Well-Being (CID3B), Pontificia Universidad Católica de Valparaíso, Valparaíso, Chile}
\affil[8]{Department of Medical Physics and Biomedical Engineering, University College London, London, UK}
\date{October 25, 2026}

\begin{document}

\maketitle

\begin{abstract}
Magnetic resonance elastography is an imaging technique sensitive to the mechanical properties of tissue that enables non-invasive diagnosis, assessment, and monitoring of soft-tissue pathologies. Nevertheless, image acquisition is costly because of the relatively long scanning times, particularly when large regions are imaged.
In this work, we employ a Parametrized Background Data-Weak approach to
compute high-resolution three-dimensional reconstructions of displacement fields
from two-dimensional elastography data. The method is based on a
poroviscoelastic tissue model in the frequency domain, which is solved numerically
to create a physics-informed training manifold for the reconstruction.
To handle real data, we consider a data-driven enrichment of the physics-informed space
that accounts for parameter localization around a particular measurement. We validate the pipeline using synthetic data as well as in vivo measurements acquired from four volunteers. Once trained, the method enables physically coherent reconstructions in real time.
\end{abstract}

\section{Introduction}

Brain tissue mechanical parameters are critical indicators for diagnosing and characterizing cerebral diseases.
Magnetic resonance elastography (MRE)~\cite{Muthupillai1995,Manduca2021,sack2022-review} has emerged as a valuable technique to estimate these biomarkers via medical imaging, strongly supporting non-invasive diagnosis and avoiding the need for risky and expensive procedures.

MRE combines phase-contrast magnetic resonance imaging (PC-MRI) with externally induced harmonic mechanical waves, typically in the frequency range of 10–100 Hz. The resulting tissue response is measured as a three-dimensional internal displacement field, which, when combined with biomechanical models of tissue and inversion techniques, enables the quantitative estimation of relevant mechanical and physical parameters, such as shear modulus, fluidity, and viscoelastic properties (see, e.g., \cite{fovargue-etal-2020, hirsch2017magnetic,sack2022-review}). Over the past decades, elastography has gained increasing clinical relevance for characterizing %
pathological tissues. Its applications include the diagnosis and staging of diseases associated with altered tissue stiffness, such as fibrosis and cancer \cite{bertalan2020, Reiter2021, Streitberger2020}. Brain elastography has also been employed for tumor characterization \cite{Bunevicius2020} and for the early detection of neurological disorders associated with changes in tissue microstructure (see, e.g., \cite{Hiscox2016}).

Recent research has also investigated
the potential of MRE for characterizing, non-invasively, fluid and solid responses, as well as
pressure-dependent biomarkers, such as increased interstitial pressure, which
can be related to the onset of neurological diseases
\cite{SOLAMEN2021457,bunecicius_etal_2020, aunan-diop_etal_2022}.
To this end, inversion techniques need to take into account
biphasic models (e.g., poroelasticity). However, the main challenge is that pressure is not directly observed in MRE images and boundary conditions, required in classical inversion techniques, are not available. Moreover, data acquired during MRE examinations are typically restricted to selected slices or regions of interest and have limited spatial resolution (on the order of millimeters).
This work is motivated by the application of variational data assimilation techniques to brain elastography data, with the goals of (i) characterizing brain poromechanics beyond image resolution, and (ii) consistently extrapolating the acquired fields beyond the imaged region.

From a mathematical perspective, the state estimation problem aims to recover a given function (e.g., a displacement field) from a limited set of observations, under the assumption that it satisfies an underlying partial differential equation.
We employ the so-called Parametrized Background Data-Weak (PBDW) approach, a variational data assimilation framework in which the state reconstruction
is sought as the solution of a least-squares optimization problem balancing
both the discrepancies with available measurements and the distance from a physical model used to describe the data.
Physical knowledge is incorporated into the PBDW framework via a reduced-dimensional linear subspace which approximates a pre-computed \textit{solution manifold} constructed from multiple solutions of the underlying model~\cite{HAIK2023115868, MPPY2015}.

PBDW has already been applied in various contexts, including, among others, hemodynamics~\cite{GLM2021,GLM2022,galarce2023bias}, cardiac electrophysiology~\cite{mantegazza2026_cardiac}, and brain mechanics~\cite{galarce2023_MRE}.
In particular, in~\cite{galarce2023_MRE}, the PBDW has been used to reconstruct displacement and pressure fields from displacement data, using an underlying poroelastic model, although that study was limited to synthetically generated data.

From the point of view of scientific machine learning, the state estimation problem can also be viewed as fitting a point in a manifold of solutions of a given equation to a sensor-measured data set \cite{lahoz2010data, lombardi_2023_review, Lemus_herrmann_2025}.
In this context, possible alternative
methods to tackle this inverse problem include
physics-informed neural networks (e.g., \cite{RAISSI2019686, ROJAS2024116904}) and convolutional autoencoders \cite{romor2023_nonLinearManifoldLearning}. Although deep learning approaches have shown promising results, they require substantial computational effort to train large neural networks. When considering large discrete problems, e.g., for the simulation of three-dimensional brain mechanics, the computational cost becomes a critical bottleneck.
Sequential methods, such as the Kalman filter (e.g., \cite{lombardi2014_sequentialHemo,bertoglio_fsi_assim}), have also been extensively used for state and parameter estimation. These approaches are based on approximating
unknown functions (for parameters and state) by
Gaussian distributions, evolving these in time using the model dynamics.
The approach considered in this work can be seen as a static variant of a sequential approach, in which time is treated as an additional model parameter and an additional correction term is included based on the available data.

\begin{figure}[!htbp]
    \centering
\includegraphics[width=\linewidth,height=0.78\textheight,keepaspectratio]{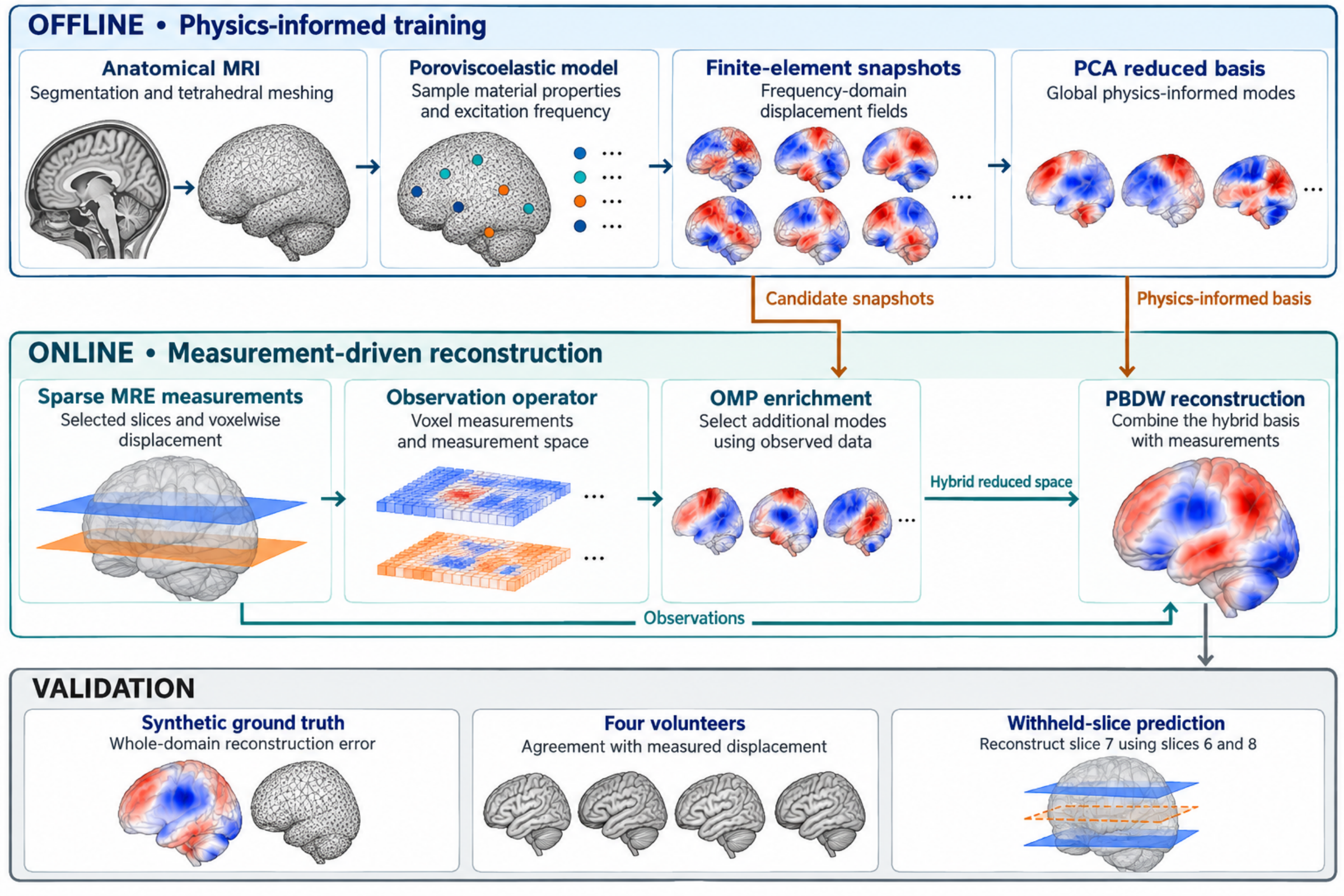}
    \caption{Schematic of the complete proposed reconstruction pipeline.}
    \label{fig:summary}
\end{figure}

The main contribution of this work is a further extension of the approach described in~\cite{galarce2023_MRE}, both from the modeling and methodological perspectives, which allows us to incorporate in vivo brain MRE measurements into the data assimilation pipeline for the first time.
This step in the pipeline presents longstanding challenges due, for example, to measurement noise, uncertainty about a suitable underlying model, and unpredictable regularity properties \cite{cohen2022_nonlinearSpaces}.
To improve the modeling of displacement data acquired via MRE, we consider a poroelastic model in the frequency domain, which allows us to describe the measurements at the frequency of interest. The equations are solved numerically using a recently proposed stabilized equal-order finite element method~\cite{Carcamo2024}.
To compute the solution manifold, we sample the parameter space of the underlying poroelastic model according to physiological ranges and available studies on brain tissue response \cite{SACK2009652}. An illustrative summary of our proposed procedure is shown in Figure \ref{fig:summary}.

To address the issues related to real data, we introduce a hybrid approach for building a data-driven and physics-informed reduced-order space used in the data assimilation.
Namely, besides the classical strategy based on principal component analysis (PCA)~\cite{GGLM2021, HAIK2023115868}, which is used to capture the main features of the solution manifold, we construct
additional data-driven functions that localize the reduced-order model depending on available observations. The approach is based on an orthogonal matching pursuit algorithm that iteratively increases the size of the reduced-order space depending on a given threshold.

We validate the approach in a synthetic example, showing that the pipeline can accurately reconstruct a numerical solution computed with the same underlying model. Next, we apply the proposed PBDW pipeline to MRE measurements acquired on selected brain slices. In this case, where a reference solution is not available, we validate the accuracy of the data assimilation algorithm by comparing the reconstructed displacement fields with the measured ones.

The results provide a valuable initial step toward the reconstruction of full three-dimensional poroelastic solutions.
The validation also shows that the PBDW reconstruction can be used to increase the resolution and regularity of the data in a physically consistent way.
Further model improvements, including more general mechanical models and more precise boundary conditions derived from MRE experiments, offer directions for future research to improve the capabilities of the method.

The rest of the paper is organized as follows.
Section~\ref{sec:recovery_algorithms}  formulates the state estimation problem from a general perspective and introduces the data assimilation algorithm considered here. Section~\ref{sbsct:omp-theory} presents our new approach for the construction of the underlying physics-informed reduced-order space adaptively taking the measurements into account. The computational model for tissue mechanics is presented in Section~\ref{sec:modelling}.
Section \ref{sec:results} presents and discusses the numerical results obtained using in silico and in vivo data, while
Section \ref{sec:conclusions} draws the conclusions.

\section{State estimation with reduced-order models}
\label{sec:recovery_algorithms}

Let us consider a partial differential equation (PDE) describing a physical system of interest, in the general form
\begin{equation}\label{eq:pde}
\cP(u, \theta) = 0,
\end{equation}
depending on a $p$-dimensional parameter vector $\theta \in \mathbb C^p$
and whose solution $u$ is sought in a Hilbert space $\cH$, endowed with an inner product $(\cdot,\cdot)$.
For a space $X \subset \cH$, we denote the orthogonal projection onto $X$ with respect to this inner product by $\Pi_X$.

In the context of this work, $\cP(u, \theta)$ (see Section~\ref{sec:modelling}) models the elastic behavior of the brain tissue.
We address the task of recovering an approximation $u^*$ (\textit{reconstruction}) of a function $u \in \cH$ starting from a set of low-resolution and localized observations or experimental measurements of the brain displacement field, under the assumption that the reconstruction approximates the physics of the underlying PDE, i.e., such that $u^*$ is close to
the manifold
    \begin{equation}
    \cM = \{ u \in \cH;\, \cP(u, \theta) = 0; \, \theta \in \bC^p\},
    \label{eq:manifold}
    \end{equation}
    of solutions of \eqref{eq:pde}.

    We follow a data assimilation framework based on reduced-order modeling, as described in \cite{BCDDPW2017}, where the solution manifold is approximated using nested reduced-dimensional spaces
    $$
    V_0 \subset \hdots \subset V_n,
    $$
    with $\text{dim}V_n = n \in \mathbb N$, and such that
    \begin{equation}\label{eq:eps_n_pca}
    d(V_n, \cM) < \epsilon_n.
        \end{equation}
    In what follows, we will refer to $V_n$ as the \textit{physics-informed} space. A detailed strategy for constructing the basis functions will be provided in Section~\ref{sbsct:omp-theory}.

    The goal of state estimation is to recover an approximation
    $u^* \in \cH$ of an unknown \textit{ground truth} state $u_{\rm GT}$ from available observations. In the context of MRE, measurements are provided as two-dimensional slices encoding values of three-dimensional displacement in each voxel. For simplicity, we consider measurements on a single image slice consisting of $M$ voxels and denote the measurement vector by $(\gamma_1,\hdots,\gamma_m)$. This vector contains $m=3M$ scalar observations corresponding to the components of the three-dimensional displacement.
    We then assume that any voxel measurement can be described by a linear functional $\ell_i(u) : \cH \rightarrow \bR$, $i=1,\hdots,m$,
    applied to the ground truth state $u_{GT}$, i.e.,
    $\gamma_i = \ell_i(u_{GT})$, for $i=1,\hdots,m$.

    Using this hypothesis, we build the \textit{measurement space}
    $$
    W_m = \text{span}\{ \omega_1, \ldots, \omega_m\},
    $$
    spanned by the Riesz representers of each measurement functional (see, e.g., the example of \cite{GGLM2021} for the case of Doppler measurements), i.e., such that
    \begin{equation}
    \ell_i(v) = (v, \omega_i),\quad \forall v \in \cH\,.
    \label{eq:rr_variational}
    \end{equation}
    The measurements are further assumed to be \textit{independent}, i.e., $\text{dim} W_m = m$. In this setting, observing a state $u \in \cH$ can be seen as the orthogonal projection of $u$ onto $W_m$, with the
    individual measurements given by the components of the projection with respect to the orthonormal basis $\{ \omega_1, \ldots, \omega_m\}$. A given set of measurements $\gamma_1,\hdots,\gamma_m$ uniquely identifies an element
    \begin{equation}\label{eq:w-mre}
        \boldsymbol{\omega} = \sum_{i=1}^m \gamma_i \omega_i \in W_m.
    \end{equation}
 The state estimation problem can thus be formulated as finding a suitable map
 \begin{equation}\label{eq:A}
 \mathcal A: \boldsymbol{\omega} \in W_m \mapsto u^* \in \cH,
 \end{equation}
 that provides a reconstruction $u^* \in \cH$ from a given vector of observations.

\begin{remark}
 For the practical solution of the data assimilation problem, the PDE model
\eqref{eq:pde} is replaced with the discrete formulation of the finite element method
used for its solution. The discrete ambient space $\cH$ is defined by the type of approximation  and its dimension depends on the number of degrees of freedom of the
considered problem.
\end{remark}

\subsection{The Parametrized Background Data-Weak approach}
The inverse problem \eqref{eq:A} is generally ill-posed, due to the high dimensionality of the
ambient space $\cH$. Existence and uniqueness of a solution can thus be guaranteed only under certain conditions.
 The Parametrized Background Data-Weak (PBDW) data assimilation framework addresses the ill-posedness by reducing the dimension of the control space, based on the reduced-order physics-informed space $V_n$, and on the measurement space $W_m$.
Namely,  given a set of displacement data acquired via MRE,
defining the vector
$\boldsymbol{\omega}_{\rm MRE}$~\eqref{eq:w-mre},
and for a given $\tilde \gamma > 0$,
we solve the following minimization problem:
\begin{align}
(u^*, v^*, \eta^*)
&= \arginf_{u\in\mathcal H,\; v\in V_n,\; \eta\in W_m} \|\eta\|^2,
\label{eq:pbdw1} \\[0.5ex]
\text{s.t.}\quad
(u ,\xi)
&= (v,\xi) + \tilde\gamma (\eta,\xi),
\; \forall \xi\in\mathcal H,
\label{eq:pbdw2} \\
(u + \tilde \lambda \eta,\psi)
&= (\boldsymbol{\omega}_{\rm MRE},\psi),
\;\forall \psi\in W_m.
\label{eq:pbdw3}
\end{align}

This formulation was originally proposed in \cite{MPPY2015}. The idea behind the optimization problem \eqref{eq:pbdw1} is to seek
a reconstruction $u^*$ composed of two contributions: (i) one component lying in the physics-informed space, and (ii) one component lying in $W_m \cap V_n^{\perp}$, which aims at correcting model bias. The magnitude of the second component is minimized to ensure that the
reconstruction remains close, in a weak sense, to the
physics-based reduced-order model $V_n$.
The parameters $\tilde{\gamma}>0$ and $\tilde{\lambda}>0$ control the magnitude of the correction term $\eta$ and the relaxation of the measurement constraint, respectively. Consequently, the reconstruction is not required to satisfy the observations exactly, i.e., $\Pi_{W_m}u^*=\omega^{\mathrm{MRE}}$ is not enforced. This relaxation allows the reconstruction to balance agreement with the measurements against consistency with the physics-informed reduced-order space, thereby mitigating the risk of overfitting to measurement noise.

We refer the reader to \cite{MPPY2015} for a detailed derivation of the Euler-Lagrange conditions for problem \eqref{eq:pbdw1} in a continuous setting.
A detailed derivation in the finite-dimensional discrete setting, in the context of the finite element method, has been provided in \cite{galarce2023_MRE}.

The practical implementation of PBDW relies on finding adequate bases $\{ \phi_1,\ldots,\phi_n \}$ and $\{ \omega_1,\ldots,\omega_m \}$ for the spaces $V_n$ and $W_m$, respectively \cite{BCDDPW2017}.
Then, using~\eqref{eq:pbdw2} and the case $\tilde \lambda = 0$, $\tilde \gamma = 1$ (presented here for simplicity and clarity, while the full formulation is retained in the numerical experiments), it follows that the reconstruction $u^*$, which solves \eqref{eq:pbdw1}, can be expressed in the form
\begin{equation}\label{eq:u-star-pbdw}
    u^* = u^*(\boldsymbol{\omega}_{\rm MRE}) = \sum_{i=1}^n c_i \phi_i + \sum_{i=1}^m \alpha_i \omega_i\,.
\end{equation}
The coefficients $c \in \bR^n$ can be computed by solving an $n \times n$ system~\cite{HAIK2023115868}
\begin{equation}\label{eq:pbdw-c}
    (G^T G)\, c = G^T l_{\text{MRE}},
\end{equation}
where $G \in \mathbb R^{m \times n}$ is the cross-Gramian matrix defined by $G_{ij} = (\omega_i, \phi_j)$, and the right-hand side $l_{\rm MRE}$ contains the voxelwise measurements
$\gamma_1,\hdots,\gamma_m$, coordinates of $\boldsymbol{\omega}_{\rm MRE}$.
The coefficients $\alpha \in \bR^m$ are then computed by projecting the weak residual in \eqref{eq:pbdw3} onto $\omega_i$, i.e.,
\begin{equation}\label{eq:pbdw-alpha}
\alpha_i = \gamma_i - \sum_{j=1}^n c_j \left(\phi_j,\omega_i\right),\; i=1,\hdots,m\,.
\end{equation}

Problem \eqref{eq:pbdw1} has a saddle-point structure. As shown in \cite{MPPY2015}, a unique solution of \eqref{eq:pbdw-c} exists provided that $n < m$ and that the inf-sup condition
\begin{equation}
\beta(V_n, W_m) := \inf_{v\in V_n} \frac{\norm{\Pi_{W_m} v}}{ \norm{v}} > 0
\label{eq:pbdw_beta}
\end{equation}
is satisfied. The inf-sup constant
$\beta(V_n, W_m)$ is given by the lowest singular value
of $G$ and it can be interpreted as the angle between the physics-informed space $V_n$ and measurement space $W_m$.
This suggests that the stability of the problem depends on the \textit{observability} of the reduced-order model, i.e., on how well the basis functions of $V_n$ are distinguished by the
observation functionals.

As shown in \cite{BCDDPW2017}, {in the noise-free and non-relaxed case, assuming that the measurement vector is the exact projection of the true state onto $W_m$,} the inf-sup constant \eqref{eq:pbdw_beta} and the
approximation error of the reduced-order model \eqref{eq:eps_n_2} provide an a priori error bound for the quality of the reconstruction:
\begin{equation}\label{eq:a-priori}
\| u_{\rm GT} - u^* \| \le \beta(V_n, W_m)^{-1} \, \eps_n\,.
\end{equation}

Equation~\eqref{eq:a-priori} states that an appropriate trade-off between these quantities is necessary.
On the one hand, increasing the dimension of the PCA basis reduces the approximation error $\eps_n$. On the other hand,
a larger space $V_n$ also reduces the value of the inf-sup constant $\beta(V_n,W_m)$ ~\eqref{eq:pbdw_beta}.

\begin{remark}
    The procedure to solve for a reconstruction is described for a general function $u$ and a general ambient space $\cH$. In the context of poroelasticity, the reconstructed state can represent either the displacement field alone or a joint vector containing both the displacement and pressure fields.
    An approach for joint reconstruction for blood flow (based on the Navier--Stokes equations) is carefully described in \cite{GLM2021}.
    Notice, however, that in the context of MRE only the displacement can be provided as a measurement. This aspect makes the joint reconstruction particularly challenging, since
    the pressure component cannot be directly observed.
\end{remark}

\begin{remark}
    MRE images provide displacement fields over selected subsets (slices) of the 3D brain domain. Hence, the PBDW allows us to extrapolate the available observations and enrich the data beyond the experimental acquisition region. To this end, the algorithm seeks the \textit{best} field (or fields), in the sense that they are physically consistent, i.e., close to the manifold $\cM$, and compatible with the experimental data.
\end{remark}

\section{Data-driven enrichment of reduced-order models} \label{sbsct:omp-theory}
The physics-informed space $V_n$
should approximate the main features of the solution manifold $\cM$ using a small number of basis functions
(Section~\ref{sec:recovery_algorithms}).
Classical techniques to construct suitable reduced-order models $V_n$ are based on (i) sampling the parameter space and defining the solution manifold by collecting the corresponding solution snapshots, i.e.,
$$
\cM = \left\{ u_1,\hdots,u_S \mid \mathcal P(u_i,\theta_i) = 0\right\},
$$
where $\theta_i$, $i=1,\hdots,S$, denote the
selected parameter samples, and (ii) building linear reduced-order models (ROMs) of dimension $n \ll S$, e.g., using principal component analysis (PCA), also called proper orthogonal decomposition (POD). The reduced basis can be constructed from the sample of $\cM$ using singular value decomposition (SVD) of the snapshot set; see, e.g., \cite{galarce2023_MRE}.
For a prescribed dimension, PCA provides the optimal linear subspace in the least-squares sense over the training snapshots, i.e., the set of $n$ basis functions that achieve the smallest possible error $\eps_n$.
The quality of the approximation, together with the observability of the space with respect to the measurements,
can be related to the quality of the overall reconstruction~\eqref{eq:a-priori}.

However, when assimilating real measurements, the overall approximation quality also depends on the ability of the
model (manifold) to capture the physics of the underlying ground truth solution and on  the measurement noise. Increasing the dimension of the physics-informed space might instead lead to an excessive degradation of the inf-sup constant.

We propose a hybrid strategy for defining a \textit{data-driven} physics-informed space explicitly taking into account the observability of  the space $V_n$ with respect to the available measurement space $W_m$.
Formally, we define $V_n$ as a direct sum of a classical PCA reduced-order model and a low-dimensional space that captures the features in the neighborhood of $\boldsymbol{\omega}_{\rm MRE} \in W_m$:
\begin{equation}\label{eq:V_n_split}
V_n = V_k^{\text{PCA}} \oplus V_l^{\text{loc}}\,.
\end{equation}
Here, the subscript denotes the dimension of the space, and $n = k+l$. 
We refer to $V_l^{\text{loc}}$ as a \textit{local} reduced-order model, to emphasize the
difference from $V_k^{\text{PCA}}$, which is built to capture
\textit{global} features of the solution manifold.

In practice, let us assume that we have built the global PCA $k$-dimensional space
$$
V_k^{\text{PCA}} = \text{span}\{\phi_1,\ldots, \phi_k\}
$$
To define $V_n$, we enrich $V_k^{\text{PCA}}$ recursively,
following an orthogonal matching pursuit (OMP) algorithm to define $l$ additional data-driven modes,
$
\phi_{k+1},\hdots,\phi_n,
$
specifically tailored to the set of measurements to be assimilated in a given instance.

The enrichment consists of two main steps. First, the current basis is projected onto the measurement space $W_m$. Next, we select a 
new basis element which, when projected onto $W_m$, maximizes the scalar product
with the component of $\boldsymbol{\omega}_{\rm MRE}$ orthogonal to the current
reduced basis.
Assuming that we have constructed a PCA space $V_k$, for $j=0,\hdots,l-1$, the algorithm is given by
\begin{equation}\label{eq:omp}
\begin{aligned}
\cK^{j} & := \text{span} \{ \Pi_{W_m} \phi_1, \ldots, \Pi_{W_m} \phi_{k+j} \},\\
\phi_{k+j+1} & := \argmax_{\phi \in \cM} \left| \left( \boldsymbol{\omega}_{\rm MRE} - \Pi_{\cK^{j}} \, \boldsymbol{\omega}_{\rm MRE}, \frac{\Pi_{W_m} \phi  }{ \norm{\phi} } \right) \right| \\
\end{aligned}
\end{equation}
where the additional modes are also orthonormalized at each step.

This data-driven enrichment of the ROM basis requires the user to choose $k$, the number of global PCA modes retained from the offline stage. The additional modes improve the approximation of the solution manifold near the true solution, thereby improving the local observability of the modes.  As observed in Section~\ref{sec:modelling}, the model constructed from this iterative algorithm will lead to a stable solution if the inf-sup constant \eqref{eq:pbdw_beta}
remains sufficiently large.

\section{Brain tissue modeling}
\label{sec:modelling}
This section introduces the details of the physical tissue model \eqref{eq:pde}, the computational method for the numerical solution, and the strategy used to sample the solution manifold.

\begin{figure}
    \centering    \includegraphics[width=0.7\linewidth,height=0.78\textheight,keepaspectratio]{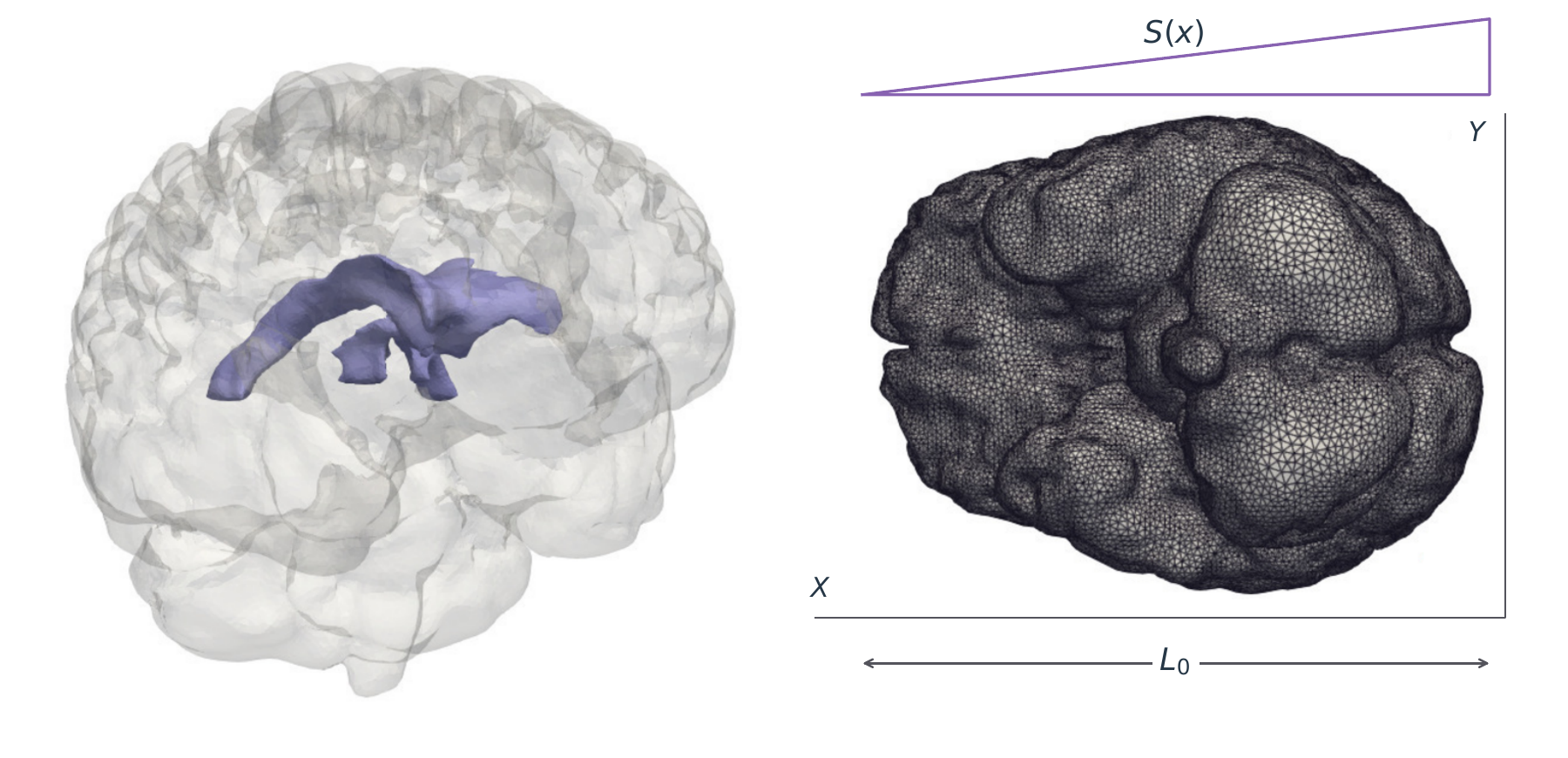}
    \caption{Computational domain and schematic of the boundary conditions.}
    \label{fig:dominio}
\end{figure}

\paragraph{Poroelastic brain model}
Let  $\Omega \subset \bR^3$ denote the computational domain representing the brain, whose boundary is composed of two disjoint surfaces
$$
\partial\Omega = \Gamma_{\text{outer}} \cup \Gamma_{\text{ventricles}},
$$
representing the outer shell of the brain ($\Gamma_\text{outer}$) and the ventricular boundaries ($\Gamma_{\text{ventricles}}$), as shown in Figure \ref{fig:dominio} (left).
We aim to simulate the tissue response under a harmonic excitation at constant frequency, modeling data acquisition during MRE. We neglect the interaction between brain tissue and the surrounding cerebrospinal fluid. In this context, a frequency-domain porous-media model for low-speed flows is suitable \cite{Sack2018}.
Specifically, we assume that tissue mechanics is described by the displacement field $\bu : \Omega \rightarrow \bC^3$ and the interstitial pressure field $p : \Omega \rightarrow \bC$, which together solve the following system of mass and momentum conservation equations~\cite{Carcamo2024,Oyarzua2016}:
\begin{equation}
    \begin{aligned}
        -\chi^2\rho \bu -\nabla\cdot\left(2\mu_e \varepsilon(\bu) - p \bI + \lambda \text{tr}\left(\varepsilon(\bu)\right)\bI\right)=\mathbf{0}, \\
        i\left(S_e+\frac{\alpha}{\lambda}\right)\chi p-i\chi\frac{\alpha}{\lambda}
        \left( p - \lambda \text{tr} \left(\varepsilon(\bu)\right) \right) -\frac{\kappa}{\mu_f}\Delta p=0.
    \end{aligned}
    \label{eq:biot}
\end{equation}
In equation \eqref{eq:biot}, the term
$$
2\varepsilon(u) = \nabla u + \nabla^T u
$$
denotes the linear kinematic strain tensor, $\chi$ is the MRE excitation frequency, $\lambda \in \bR$ is the first Lamé parameter, and $\mu_e \in \mathbb C$ is the complex shear modulus, whose real part $\Re\{\mu_e\}$ models  the elastic behavior of soft tissue and $\Im\{\mu_e\}$ models the phase delay due to wave attenuation or loss properties.
The parameter $\kappa$ stands for the tissue permeability, $\mu_f$ for the fluid viscosity, $\alpha$ is the Biot-Willis coupling parameter, and $S_e$ is a mass-storage parameter. This model assumes Darcy flow for the filtration velocity, which is then eliminated from the system of equations.

\begin{remark}
System \eqref{eq:biot} describes the tissue as a linear poroelastic material. This choice is, in our opinion, a reasonable trade-off between model complexity, realistic soft-tissue properties, and the required computational effort for the numerical solution. The incorporation of nonlinear constitutive relations and detailed modeling of the interaction between soft tissue and the surrounding cerebrospinal fluid will be topics for future research.
\end{remark}

\paragraph{Boundary conditions}
The system \eqref{eq:biot} is completed by the following boundary conditions designed to mimic the displacement
acquisition via MRE. On $\Gamma_{\text{outer}}$ we impose a harmonic Neumann excitation at frequency $\chi$, with an amplitude that is maximal ($A \in \bR$) in the occipital region and progressively decreases toward the frontal region, i.e.,  %
\begin{equation}\label{eq:bc-u-outer}
\sigma \cdot \mathbf{n}=\left[0,s(x),0\right],\;\mbox{on}\;\Gamma_{\text{outer}},
\end{equation}
with $s(x)=A ( 1-{x}/{L_0})$, where $L_0$ is the length of the domain in the $x$-direction (Figure~\ref{fig:dominio}, right).
A zero Dirichlet condition is assumed on the ventricular surface, i.e.,
\begin{equation}\label{eq:bc-u-vent}
u = 0,\;\mbox{on}\;\Gamma_{\text{ventricles}}\,.
\end{equation}

Concerning the pressure field, we assume that intracranial and ventricular pressures remain constant over the timescale of an MRE examination, which translates into a homogeneous Dirichlet boundary condition
\begin{equation}\label{eq:bc-p}
p=0,\;\mbox{on}\;\Gamma_{\text{outer}}  \cup \Gamma_{\text{ventricles}}\,.
\end{equation}

\section{Numerical results}
\label{sec:results}

This section presents the results for the reconstruction of three-dimensional displacement fields from MRE images. We first discuss practical aspects of the methodology, including manifold sampling (Section~\ref{ssec:sampling}) and the construction of the measurement space (Section~\ref{sec:Observability}). Next, we validate the algorithm with in silico data from numerical simulations (Section~\ref{ssec:insilico}) and with in vivo data (MRE displacements) from four volunteers (Section~\ref{ssec:invivo}).

All the numerical results presented in this section have been obtained using the high-performance software MAD (see \cite{galarceMAD}, \cite[chapter 5]{galarceThesis}), which combines a parallel finite-element library, built upon MPI and PETSc \cite{petsc, mpi}, and a
parallelized implementation of PBDW. MAD has been systematically used in research involving fundamental finite element solvers \cite{GALARCE202540, MELLA2026108145, galarce2025_bingham} and PBDW \cite{GALARCE2025110374, GLM2021, rivera2026_solar}.

\subsection{Computational domain generation}\label{ssec:comp-domain}

Whole-brain T1-weighted MPRAGE images were acquired from four volunteers using the following parameters: repetition time (TR) 2300 ms, echo time (TE) 2.27 ms, field of view (FoV) 250 × 250 × 192 mm$^3$, matrix size 256 × 256 × 192, and voxel size 0.98 × 0.98 × 1.0 mm$^3$. %
The images were segmented using \textsf{3D Slicer}\footnote{\url{https://www.slicer.org/}} to create STL representations of the outer and ventricular surfaces. Tetrahedral volume meshes were generated using
\textsf{Gmsh} \cite{Geuzaine2009-gmsh}. The resulting computational meshes contain approximately 300,000 vertices and 1.8 million tetrahedra.

\subsection{Manifold sampling and model-order reduction}
\label{ssec:sampling}
The solution manifold $\cM$ is built by sampling the parameters in equation \eqref{eq:biot} and solving the corresponding model equations. The approximation  properties of the physics-informed space $V_n$, which is constructed starting from the solution manifold, strongly depend on the sampling of the parameter space, which defines the number of available training points and  the variety of the physical features described by the corresponding solutions.

For the numerical solution of \eqref{eq:biot}, completed with
boundary conditions \eqref{eq:bc-u-outer}, \eqref{eq:bc-u-vent}, \eqref{eq:bc-p}, we employed
a finite element method based on the scheme recently proposed and analyzed in
\cite{Carcamo2024}.  The formulation is based on introducing an auxiliary scalar variable (total pressure) and on a stabilized equal-order discretization with linear finite elements for all unknowns (see~\cite{Carcamo2024} for further details).
In the considered case, the resulting discrete problem (displacement, pressure, and total pressure) has about 2.5 million degrees of freedom considering the real and imaginary parts of all unknowns in three dimensions.
Given the size of the discrete problem, an efficient sampling strategy is therefore necessary to avoid excessively increasing the overall computational cost of the training stage.

We restrict the sampling to
$\lambda$, $\kappa$, $\chi$, and $\mu_e$.
The Biot-Willis parameter is kept constant, $\alpha = 1$, as well as the mass storage coefficient $S_e$, which is computed from the elastic properties using a Skempton parameter of unity (see~\cite{Carcamo2024}). Permeability ($\kappa$) and frequency ($\chi$) are sampled from Gaussian distributions, defined using values reported in the literature and frequency ranges for MRE acquisitions, respectively.

\begin{figure}[!htbp]
    \centering
    \includegraphics[width=0.65\linewidth,height=0.78\textheight,keepaspectratio]{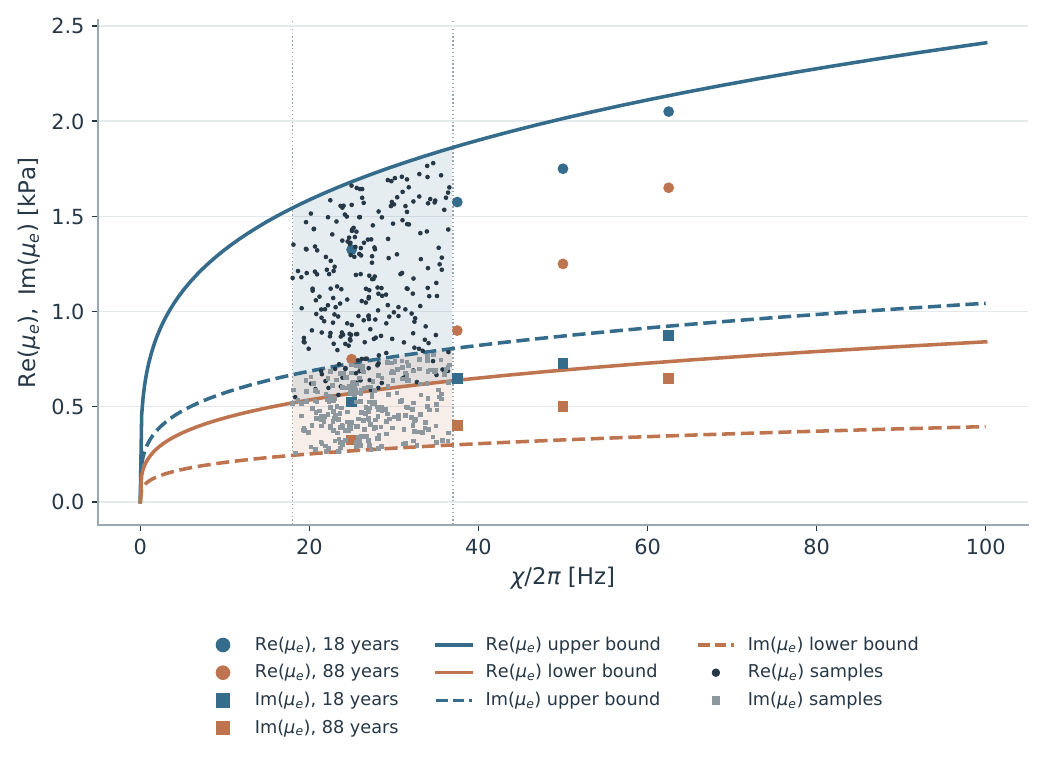}
    \caption{Sampling of the complex Lamé coefficient $\mu_e$, showing $\Re\{\mu_e\}$ (solid lines/circles) and $\Im\{\mu_e\}$ (dashed lines/squares), as a function of $\chi/2\pi$. Markers show reference values for 18-year-old (blue) and 88-year-old (red) patients extracted from \cite{SACK2009652}, while black/gray points correspond to values used for the sampling process. The colored curves are the spring-pot bounds, and the shaded region highlights the range between the two bounds over 18--37~Hz.}
    \label{fig:damping-sampling}
\end{figure}

The sampling of the shear modulus ($\mu_e$) is based on the work of \cite{Papazoglou2012} and \cite{SACK2009652}.
We assume a spring-pot damping model that resembles a fractal ladder of springs and dashpots that fit experimental data from brain MRE measurements. Thus, we define two spring-pot curves that contain all the data shown in \cite{SACK2009652}, so that realistic ratios between $\Re\{\mu_e\}$ and $\Im\{ \mu_e\}$ are considered. Depending
on the frequency $\chi$, we obtain a uniform sampling of the coefficient
$\mu_e \in [\mu_e(\chi)^{\text{min}},\mu_e(\chi)^{\text{max}}]$
between the values
\begin{equation}\label{eq:mu_sampling}
\mu_e(\chi)^{\text{max}} = \left(4.92\times 10^{2}\right)(i\chi)^{0.26},
\;
\mu_e(\chi)^{\text{min}} = \left(1.53\times 10^{2}\right)(i\chi)^{0.28}.
\end{equation}

\begin{figure}[!htbp]
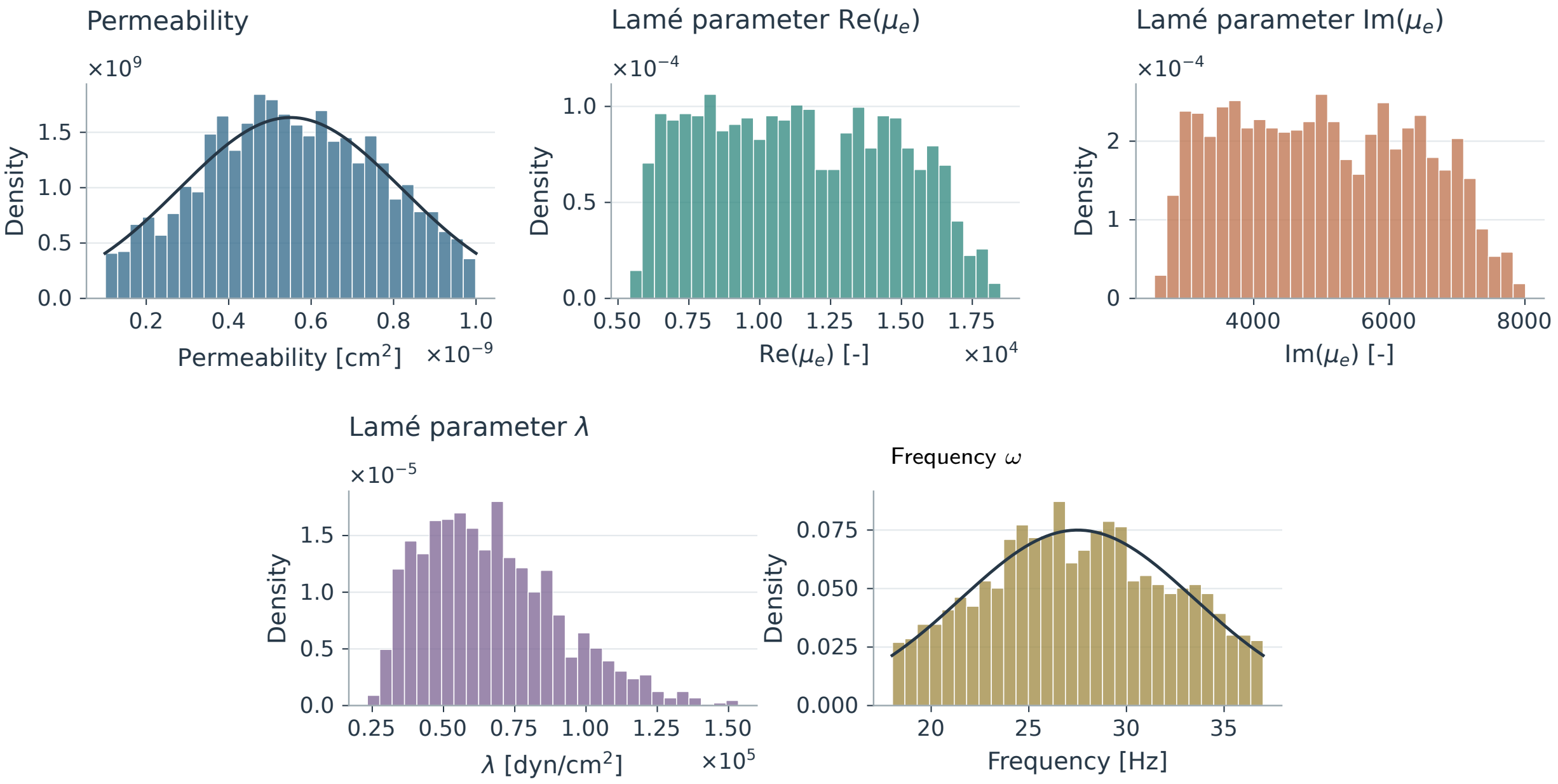

    \centering
    \revisedHistogram
    \caption{Empirical histograms for parameter space sampling.}
    \label{fig:histograms}
\end{figure}

The curves for $\Re\{\mu_e\}$ and $\Im\{\mu_e\}$ based on \eqref{eq:mu_sampling} are shown in Figure \ref{fig:damping-sampling}, along with data from the 88-year-old and 18-year-old patient cohorts from \cite{SACK2009652}. The Lamé parameter $\lambda$ is computed from the standard elastodynamics formula $\lambda = (E \nu)/((1+\nu)(1-2\nu))$, where $E=2 \Re \{ \mu_e(\chi)\} (1 + \nu) $, and the Poisson ratio $\nu$ is sampled from an uniform distribution within the ranges 0.4 and 0.45. The corresponding parameter ranges and properties of the considered distributions are summarized in Table \ref{tab:parameters-corrected}. Empirical histograms associated with each parameter are shown in Figure \ref{fig:histograms}.

\begin{table}[!htbp]
    \label{tab:parameters}
    \renewcommand{\arraystretch}{1.4}
    \centering
    \caption{Summary of the sampling strategy for the definition of the solution manifold. }
    \label{tab:parameters-corrected}
    {\small \begin{adjustbox}{max width=\linewidth}\begin{tabular}{|l|l|l|l|}
        \hline
        \textbf{Parameter} & Distribution & \textbf{Minimum} & \textbf{Maximum} \\ \hline
        \textbf{$\lambda$ {[Pa]}} & -                 & 2.3e4             & 1.5e5             \\ \hline
        $\kappa$  {[}cm2{]}  %
        & $\mathcal N(5.5e-10,2.7e-10)$      & 1e-10          & 1e-9           \\ \hline
        $\chi$ {[}Hz{]}
        & $\mathcal N(27.5 ,6)$            & 18              & 37              \\ \hline
        \textbf{$\Re\{\mu_e\}$ {[Pa]}}& uniform& $\left(1.53\times 10^{2}\right)(\chi)^{0.28}\cos(0.28)$ & $\left(4.92\times 10^{2}\right)(\chi)^{0.26}\cos(0.26)$\\ \hline
        \textbf{$\Im\{\mu_e\}$ {[Pa]}}& uniform&  $\left(1.53\times 10^{2}\right)(\chi)^{0.28}\sin(0.28)$ & $\left(4.92\times 10^{2}\right)(\chi)^{0.26}\sin(0.26)$\\
        \hline
    \end{tabular}\end{adjustbox}
    }
\end{table}

The sampling process leads to a set of $S=2048$ numerical solutions of the governing equations, which are gathered in a \textsl{snapshot matrix} $\bA \in \bR^{\cN \times S}$, where $\cN$ denotes the dimension (degrees of freedom) of the numerical solution (roughly proportional to the number of mesh vertices for linear finite elements).

\begin{figure}[!htbp]
    \centering
    \includegraphics[width=0.9\linewidth,height=0.78\textheight,keepaspectratio]{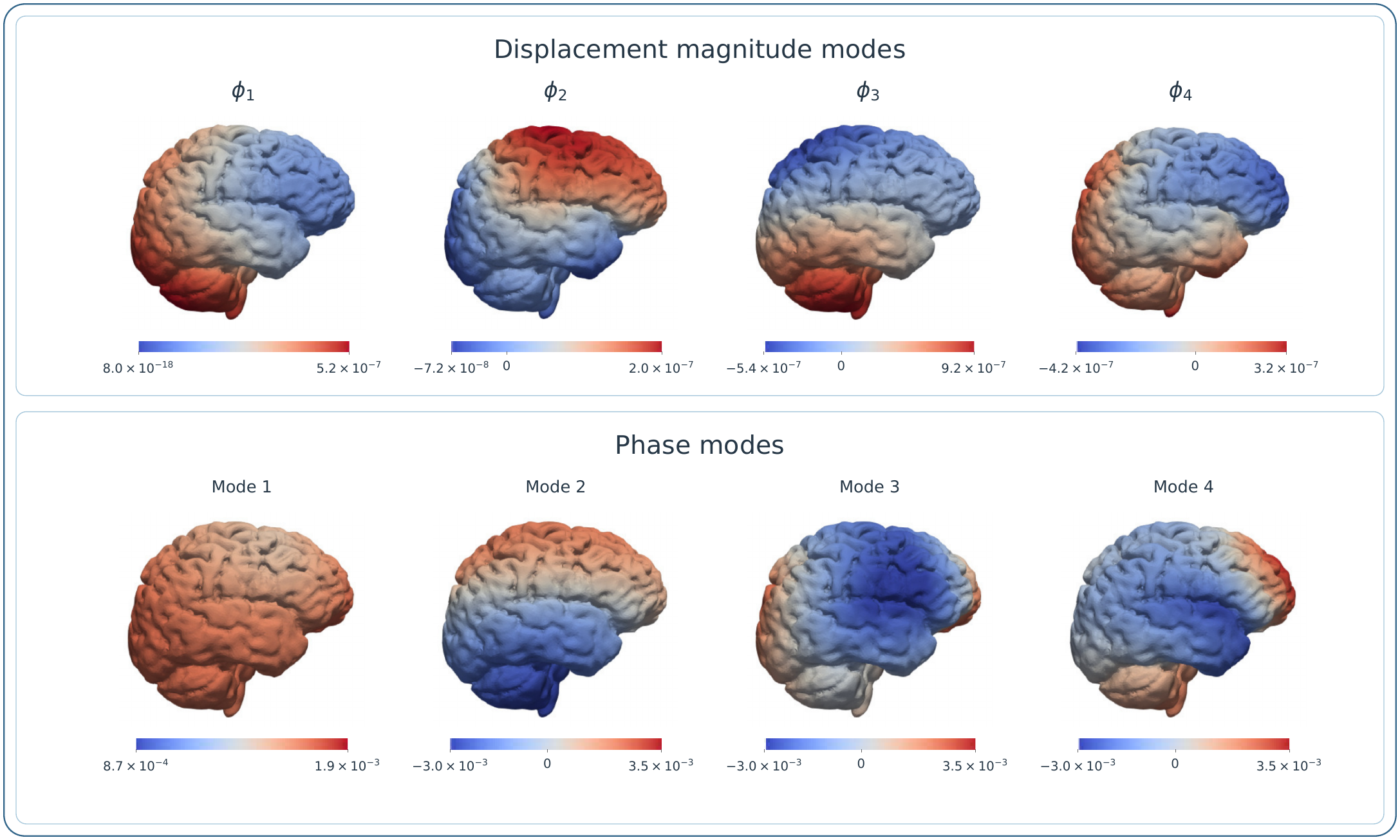}
    \caption{First four PCA modes for displacement magnitude (top) and phase (bottom).}
    \label{fig:pca_modes}
\end{figure}

As described in Sections~\ref{sec:recovery_algorithms} and \ref{sbsct:omp-theory}, we first compute a reduced-order space $V_k^{\text{PCA}}$, of dimension $k$, via PCA. The first four PCA displacement modes are depicted in Figure \ref{fig:pca_modes}. Denoting the singular values of the matrix $\bA$ by $\sigma_1 > \ldots > \sigma_{\text{min}\{ \cN, S\}}$,
we can evaluate the approximation error $\epsilon_k$ \eqref{eq:eps_n_pca} of the $k$-dimensional reduced-order model via~\cite{trefethen97}:
\begin{equation}\label{eq:eps_n_2}
\epsilon_k^2 = \dfrac{\sum_{i={k+1}}^{\text{min}\{ \cN, S\}} \sigma_i^2 }{\sum_{i=1}^{\text{min}\{ \cN, S\}} \sigma_i^2 }.
\end{equation}
    
The decay of the approximation error as a function of the
number of modes characterizes the complexity of the physics of the underlying
manifold and, at the same time, quantifies the ability of the low-dimensional
model to capture the main features.

\begin{figure}
    \centering
    \includegraphics[width=0.5\linewidth,height=0.78\textheight,keepaspectratio]{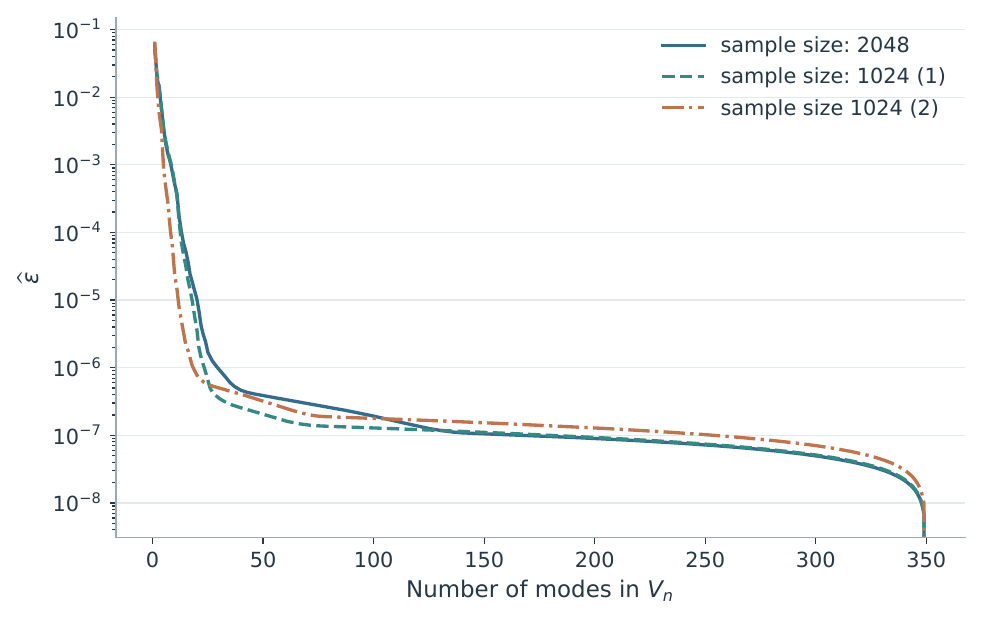}
    \caption{Model reduction approximation error \eqref{eq:eps_n_2} as a function of the dimension, for three different manifolds: two constructed from 1024 samples (green and orange) and one with 2048 samples (blue curve).}
    \label{fig:rom_analysis}
\end{figure}

Figure~\ref{fig:rom_analysis} shows the approximation error \eqref{eq:eps_n_2} as a function of the reduced-order model dimension for the brain model considered here.
The decay of the error was used to assess the convergence of the manifold sampling. Namely, we observe that increasing the sample size from 1024 to 2048 did not considerably affect the decay of the approximation error
(Figure~\ref{fig:rom_analysis}).

\subsection{The measurement space}
\label{sec:Observability}

\begin{figure}
    \centering
    \includegraphics[width=0.7\linewidth,height=0.78\textheight,keepaspectratio]{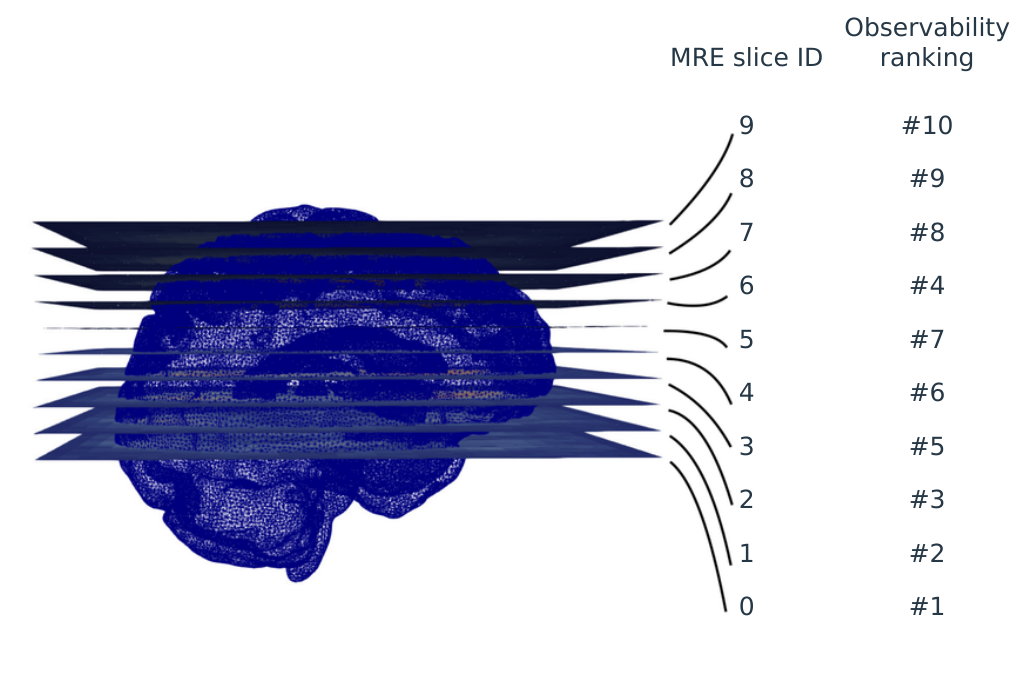}
    \caption{Available slices for the volunteer considered here. The slices are ranked in terms of observability, according to the inf-sup constant and the error bound \eqref{eq:a-priori}.}
    \label{fig:ranking}
\end{figure}

For the measurements, we consider displacement fields acquired via MRE from four volunteers. As a first step, we study observability by varying the position of the slice for a fixed
case (see Figure~\ref{fig:ranking}).
We consider low-resolution MRE, with a voxel size of 6.559~mm $\times$ 6.559~mm $\times$ 8.511~mm.

\begin{figure}
    \centering
    \includegraphics[width=0.8\linewidth,height=0.78\textheight,keepaspectratio]{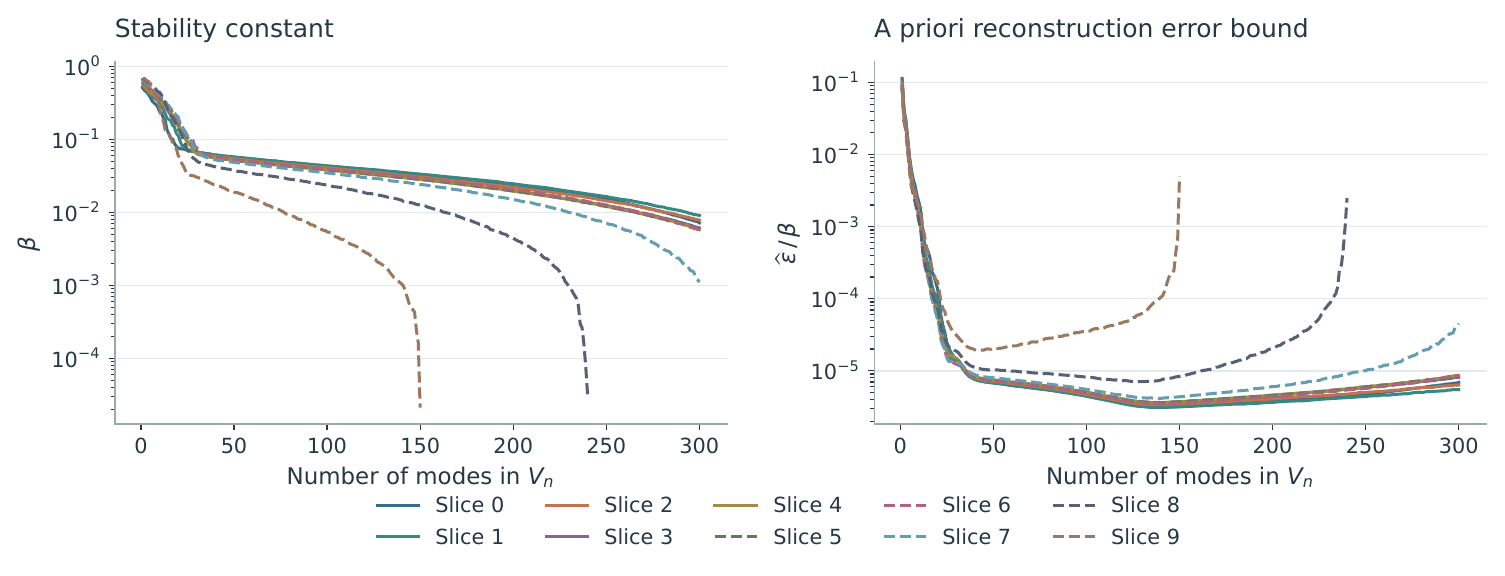}
    \caption{Stability constant $\beta$ (left) and a priori reconstruction error bound (right) as functions of the dimension of the physics-informed (PCA) space $V_n$ using voxel measurements on slices at different positions (see Figure~\ref{fig:ranking}). The results show that, as we approach the superior region of the brain, the ability of the observations to capture the dynamics decreases.
    }
    \label{fig:ranking_beta}
\end{figure}

For each slice position, the measurement space $W_m$ is defined by the Riesz representers of the observations, which are computed by solving \eqref{eq:rr_variational}, for $i=1,\hdots,m$ via finite elements.
In the discrete setting, this step consists of solving a linear system arising from an inner-product variational problem; the resulting system can be solved efficiently.
We then compute the cross-Gramian matrix $G$ with entries $G_{ij} = (\omega_i, \phi_j)$ and the inf-sup constant $\beta$, defined in~\eqref{eq:pbdw_beta}, which is the smallest singular value of $G$.
Figure \ref{fig:ranking_beta} shows the value of $\beta$ as the dimension of the reduced-order model $V_n$ increases (with $V_n$ constructed using PCA), as well as the a priori error bound \eqref{eq:a-priori} for the different slices. In Figure \ref{fig:ranking}, right, the slices are then ranked based on the values of the error bound.

\begin{remark}
   The results in Figure \ref{fig:ranking_beta} show how the estimate $\epsilon_n \beta(W_m,V_n)^{-1}$ degrades as we center the acquisition region of the MRE sequence in the upper part of the brain.
This procedure also provides insights into how to optimally locate the acquisition region during examination. Optimal sensor placement strategies have recently been investigated in the context of PBDW (see, e.g., \cite{GALARCE2025110374, HAIK2023115868}). This topic lies, however, outside the scope of this work.
Further research in the context of MRE sensor placement will be considered in future work.
\end{remark}

Notice that the ranking of the slices only depends on their position, but not on the actual value of the measurements.  In other words, the observability
ranks the slices based on the section of the brain they allow us to observe and
on the number of voxels contained in the physical domain. In particular,
slices located at the upper part (8 and 9) have a very low observability value.
Moreover, to ensure the stability of the problem, the condition
$n<m$ should hold, but this is no longer the case if too many voxels are outside the
computational domain. On the other hand, the lower observability of middle slices (3, 4, and 5) can be associated with the presence of the ventricles.

\subsection{Reconstruction from in silico data}
\label{ssec:insilico}
We first validate the reconstruction pipeline by considering a ground truth solution
$u_{GT}$ obtained from a numerical simulation of \eqref{eq:biot} for a particular parameter configuration not included in the training set $\cM$, and computing the
measurements by projecting it onto $W_m$, i.e.,
$$
\boldsymbol{\omega}_{\rm MRE} = \Pi_{W_m} u_{\text{GT}}\,.
$$

For this test, we consider a reduced-order model $V_n$ constructed exclusively from PCA modes, with $n=55$.

As in Section~\ref{sec:Observability}, we consider a single brain geometry but different slice positions defining different options for $W_m$. For each case, we compute the corresponding PBDW reconstruction
$u^*(\boldsymbol{\omega}_{\rm MRE})$ \eqref{eq:u-star-pbdw} by solving \eqref{eq:pbdw-c}, and evaluate the reconstruction error:
\begin{equation}
    e_{\Omega} (u^*(\boldsymbol{\omega}_{\rm MRE}^s)) = \frac{ \norm{u_{\text{GT}} - u^*(\boldsymbol{\omega}_{\rm MRE}^s)}}{\norm{u_{\text{GT}}}},
    \label{eq:apost_error}
\end{equation}
where $s=0,1,\hdots,9$ is the index of the observed slice and
$\| \cdot \|$ denotes the standard $L^2$-norm on $\Omega$.
The values of the reconstruction error for different slices are reported in Table \ref{tab:results_synthetic}, showing that, for the
worst slice, it remains below 0.4 percent.
Although this test uses synthetic data, it is necessary to validate the overall behavior of the method, including through comparison with the results obtained using an undamped tissue model in the time domain~\cite{galarce2023_MRE}.
\begin{table}[!htbp]
    \centering

    \begingroup
    \small
    \setlength{\tabcolsep}{5pt} %
    \renewcommand{\arraystretch}{1.1}
    \begin{adjustbox}{max width=\linewidth}\begin{tabular}{|c|c|c|c|c|c|c|c|c|c|c|}
    \hline
    \textbf{Slice ID} & 0 & 1 & 2 & 3 & 4 & 5 & 6 & 7 & 8 & 9 \\ \hline
    \textbf{Rel. error}
    & \cellcolor{red!20}7.0e-4
    & \cellcolor{red!60}2.1e-3
    & \cellcolor{red!20}7.0e-4
    & \cellcolor{red!15}6.0e-4
    & \cellcolor{red!30}8.0e-4
    & \cellcolor{red!20}7.0e-4
    & \cellcolor{red!20}7.0e-4
    & \cellcolor{red!20}7.0e-4
    & \cellcolor{red!40}1.0e-3
    & \cellcolor{red!100}3.3e-3 \\ \hline
\end{tabular}\end{adjustbox}
\caption{Relative error on the whole domain \eqref{eq:apost_error} using synthetic measurements on a single slice and a reduced-order model built from $k=55$ PCA modes. Darker cell color indicates a larger error.}
    \label{tab:results_synthetic}
    \endgroup
\end{table}

\begin{figure}[!htbp]
    \centering
    \includegraphics[width=0.8\linewidth,height=0.78\textheight,keepaspectratio]{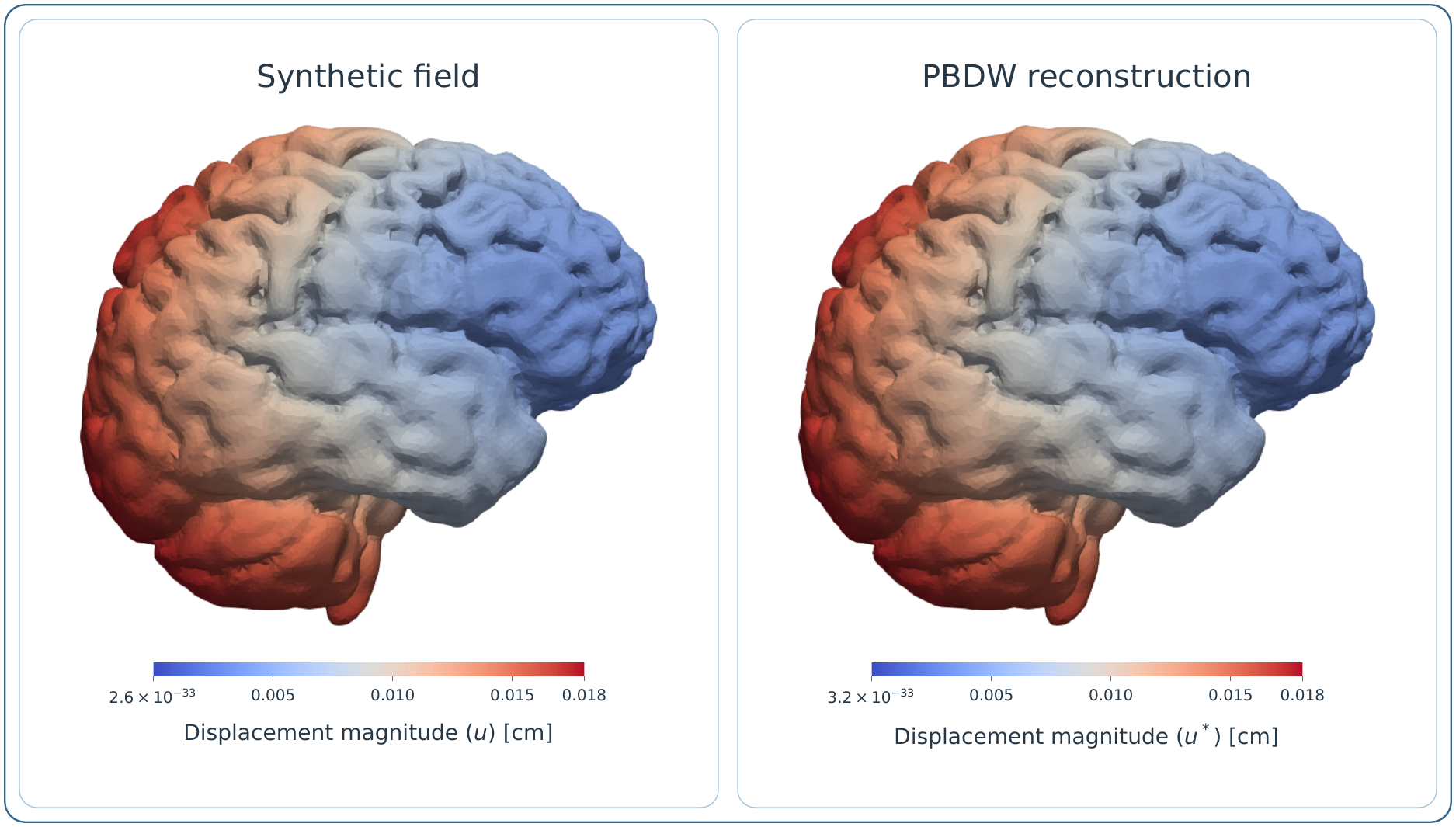}
    \caption{Reconstruction of the solution field on the whole brain from synthetic measurements on a single slice (slice 6). Left: synthetic ground truth on the slice. Right: reconstructed high-resolution field on the slice. }
    \label{fig:synthetic-four}
\end{figure}

Figure \ref{fig:synthetic-four} shows the results in the particular case
$s=6$. The results highlight the capabilities of PBDW to extrapolate the full three-dimensional field from 2D low-resolution data, and, at the same time, to improve the resolution in the acquisition region.

\subsection{Reconstruction from in vivo experimental data}\label{ssec:invivo}
Next, we consider in vivo measurements acquired via multifrequency MRE using the protocol described in \cite{KlemmerChanda2024}.
In this scenario, we do not have access to any reference ground truth solution to validate the results.
Therefore, to assess the quality of the solution, we consider two aspects.
First, we examine the super-resolution potential of the data assimilation method, i.e., of delivering a physics-consistent high-resolution field (depending on the discretization) on the observed slice, starting from low-resolution data. Next, we perform a cross-validation test by comparing the reconstructed displacement field with the measurements on slices that were not used for reconstruction.

\begin{figure}[!htbp]
    \centering
    \includegraphics[width=1\linewidth,height=0.78\textheight,keepaspectratio]{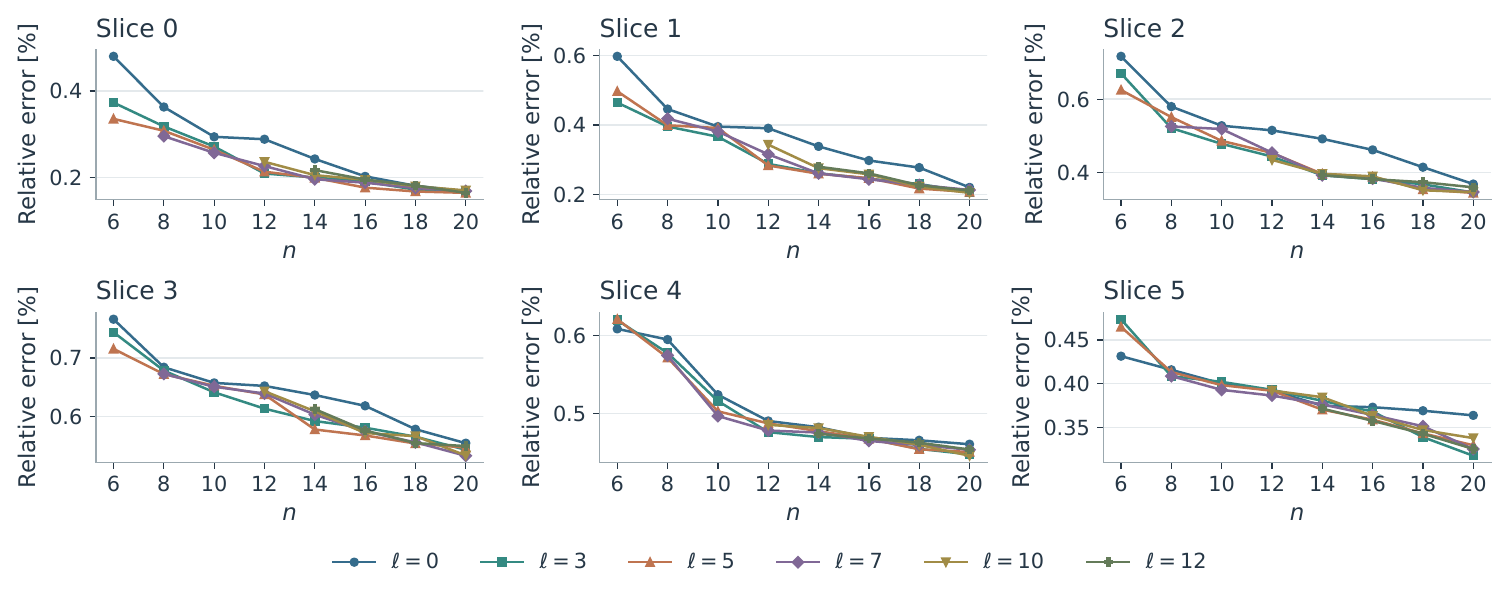}
    \caption{Single-slice reconstruction error defined in \eqref{eq:error_super} using in vivo MRE data, with a purely PCA-based physics-informed space ($l=0$) and additional localized data-driven modes ($l>0$).}
    \label{fig:OMP_vs_POD}
\end{figure}

\textbf{Data acquisition:} Four volunteers were examined on a 3-T MRI scanner (MAGNETOM Lumina, Siemens Healthineers, Erlangen, Germany) equipped with a 32-channel head coil. Mechanical vibrations at 20, 25, 30, and 35~Hz were sequentially introduced into the brain using two pressurized-air pads positioned beneath the head. Three-dimensional wave fields at each frequency were encoded in 40 transverse slices covering a central brain slab using a single-shot spin-echo sequence with echo-planar imaging readout.
The AutoAlign tool (Siemens Healthineers, Erlangen, Germany) was used for standardized positioning of the imaging volume. For each motion-encoding direction and vibration frequency, eight equidistant phase offsets were acquired using a flow-compensated motion-encoding gradient with an amplitude of 34 mT/m. The remaining acquisition parameters were as follows: repetition time (TR) 4700 ms, echo time (TE) 70 ms, field of view (FoV) 202 × 202 × 80 mm$^3$, matrix size 126 × 126 × 40, and voxel size 1.6 × 1.6 × 2.0 mm$^3$. The total MRE acquisition time was 7 min 57 s.
MRE data were then registered to the anatomical MPRAGE data (see Section~\ref{ssec:comp-domain}) describing the full brain surface, mapping the image voxels onto the
computational mesh. For the data assimilation, we considered only the measurements acquired at a frequency of 20~Hz.

\begin{figure}[!htbp]
    \centering
\includegraphics[width=1\linewidth,height=0.78\textheight,keepaspectratio]{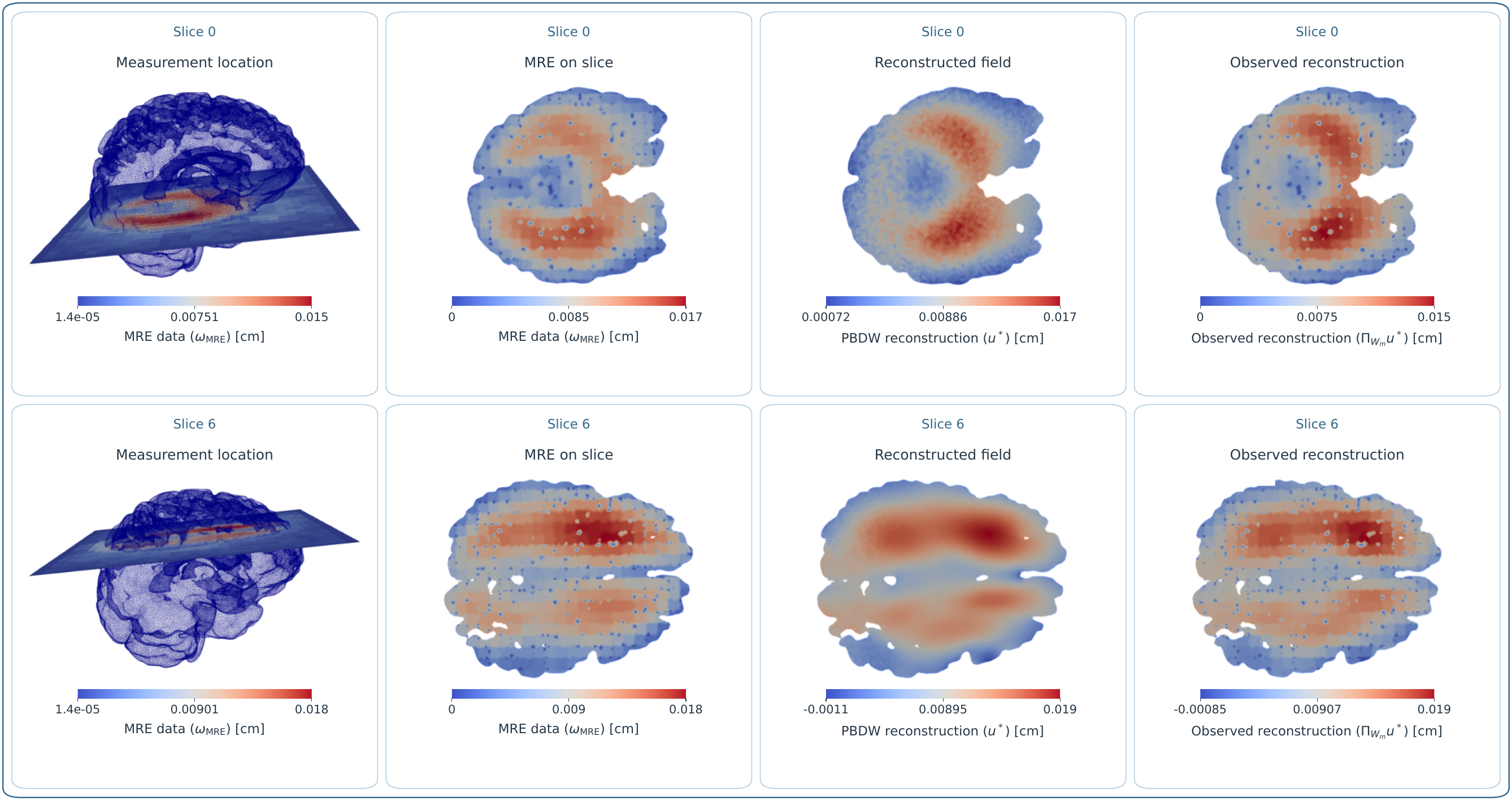}
    \caption{Field reconstruction from experimental MRE data.}
    \label{fig:experimental-four-0}
\end{figure}

\textbf{Super-resolution for single-slice reconstruction:} We compare the assimilated field to the (low-resolution) image on a single slice,
considering the following metric
\begin{equation}
    e_s \left(u^*(\boldsymbol{\omega}_{\rm MRE}^s)\right) = \frac{\norm{\boldsymbol{\omega}_{\rm MRE}^s - \Pi_{W_m^s} u^*}_{\Gamma_s}}{\norm{\boldsymbol{\omega}_{\rm MRE}^s}_{\Gamma_s}}.
    \label{eq:error_super}
\end{equation}
Here, $s = 0,\hdots,6$ denotes the index of the slice and $\Gamma_s$ stands for the
subset of slice $s$ contained in $\Omega$. The formulation \eqref{eq:pbdw2}, \eqref{eq:pbdw3} is employed with $\tilde \lambda = \tilde \gamma = 0.01$.

We focus on a single brain geometry first.
Figure~\ref{fig:OMP_vs_POD} shows the metric \eqref{eq:error_super} considering
observations from six different slices, with each slice reconstructed independently.
We investigate the role of the
dimension of the physics-informed space $V_n$, decomposed as in
\eqref{eq:V_n_split}, also considering different numbers of
additional localized data-driven modes \eqref{eq:omp}.

When using measurement slices with high observability (e.g., 0, 1 or 2), pure global PCA modes underperform the mixed approach with localized data-driven modes ($l>0$). Figure \ref{fig:OMP_vs_POD} confirms this trend for all slices (the blue curve consistently shows a larger value of the metric in \eqref{eq:error_super}).

\begin{figure}[!htbp]
    \centering
\includegraphics[width=0.65\linewidth,height=0.78\textheight,keepaspectratio]{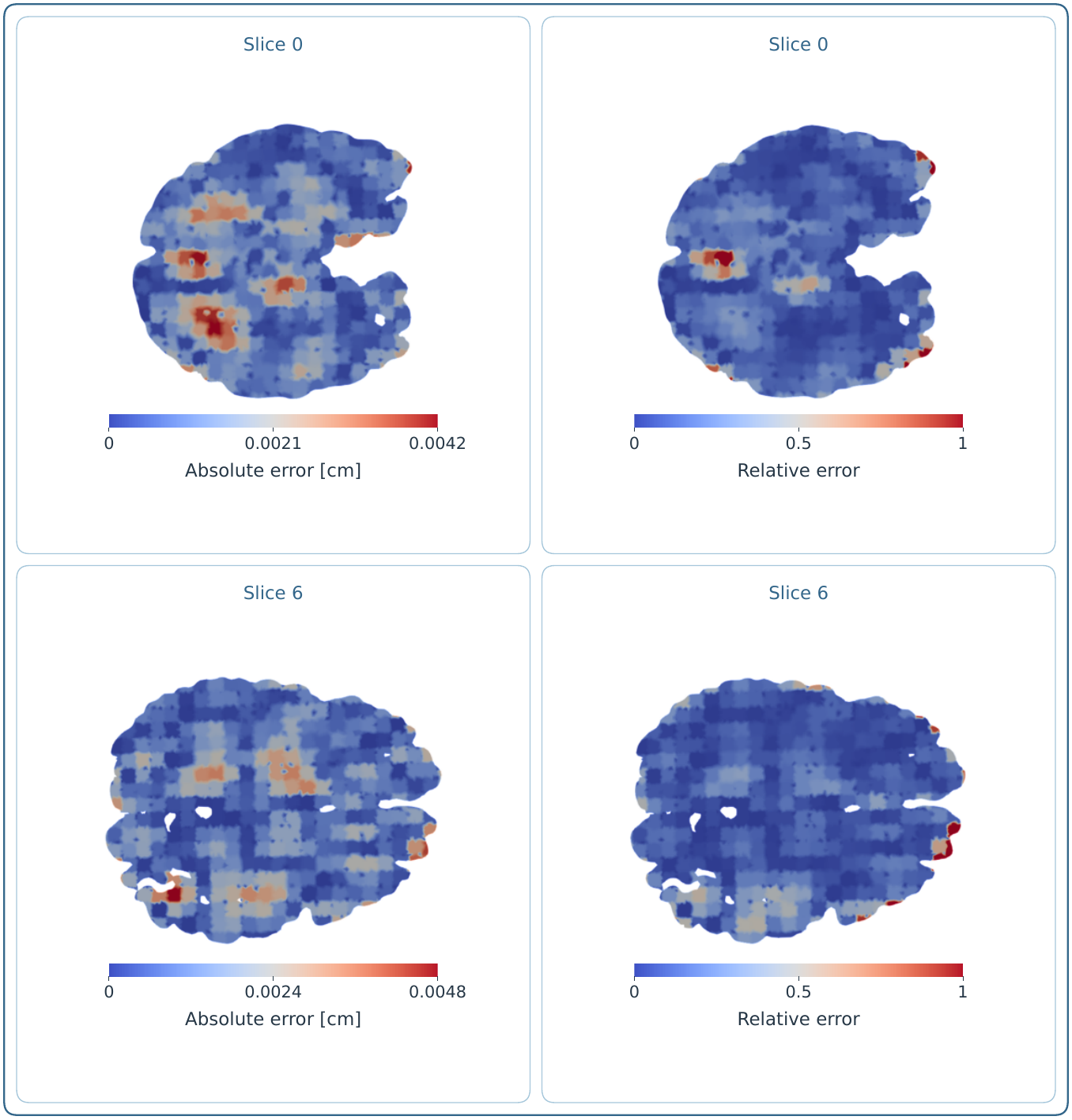}
    \caption{Absolute and relative error metrics from \eqref{eq:error_super}.}
    \label{fig:experimental-two-6}
\end{figure}

\begin{figure}[!htbp]
    \centering
    \includegraphics[width=0.5\linewidth,height=0.78\textheight,keepaspectratio]{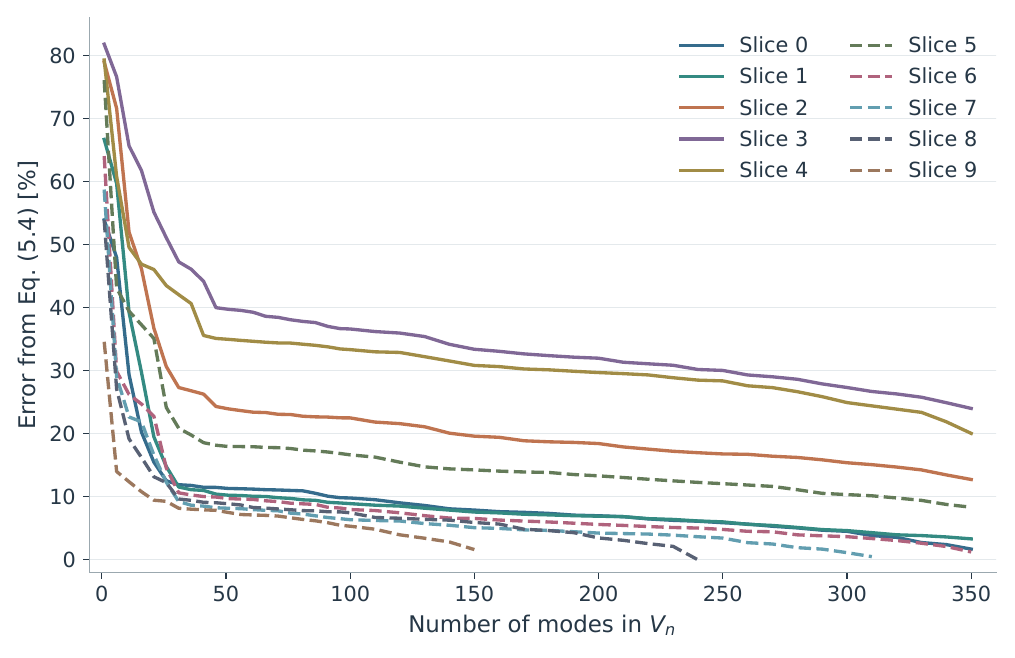}
    \caption{Mean relative error defined in \eqref{eq:error_super} as the number of modes in $V_n$ increases.}
    \label{fig:experimental-all}
\end{figure}

It is important to observe that, in the case of real data, increasing the number of PCA modes might yield an excessive model bias, which does not improve the overall quality of the approximation. Data-driven modes can therefore provide additional flexibility more effectively.
An example is shown for slice 5, where the PCA error does not improve
after $n=14$, while adding a few data-driven modes makes it possible to obtain a better solution.
At the same time, further increasing the number of modes results in reduced stability and
a slightly larger error.

Figure \ref{fig:experimental-four-0} shows the displacement reconstruction details in the acquisition region for
slices 0 and 6. For slice 0, we use $n=20$ (total modes) and $l=10$ (data-driven modes),
achieving a relative error \eqref{eq:error_super} of 16.8\%. Slice 6 is reconstructed
with $n=25$ and $l=10$, with an error of $14.8\%$. In addition, the in-slice reconstruction is tested in
Figure \ref{fig:experimental-two-6}, where voxelwise absolute and  relative errors are shown. We observe that localized regions of the slice account for the error peaks, particularly near the tissue boundary.

Next, we test the reconstruction pipeline on the four geometries with the corresponding
MRE datasets and independent reduced-order models constructed from 2048 simulations each. ROM construction and data-driven mode selection follow the same procedures for all four geometries. In Figure \ref{fig:experimental-all} we see  the mean error defined in \eqref{eq:error_super} across the four volunteers as the dimension of the hybrid ROM increases, for all the available MRE slices. The error in Figure \ref{fig:experimental-all} only concerns
a comparison within the measurement space. Therefore, although the indicator $\eqref{eq:error_super}$ decreases as the number of modes increases,
the behavior of the reconstruction on the whole domain might suffer from instabilities, since the inf-sup constant $\beta(W_m,V_n)$ decreases with $n$. Furthermore, one would expect overfitting phenomena to arise as $n$ grows,
forcing the reconstruction to match the measurements in the observed region, while failing to control extrapolation errors elsewhere in the domain.

\begin{figure}[!htbp]
    \centering
    \includegraphics[width=1\linewidth,height=0.78\textheight,keepaspectratio]{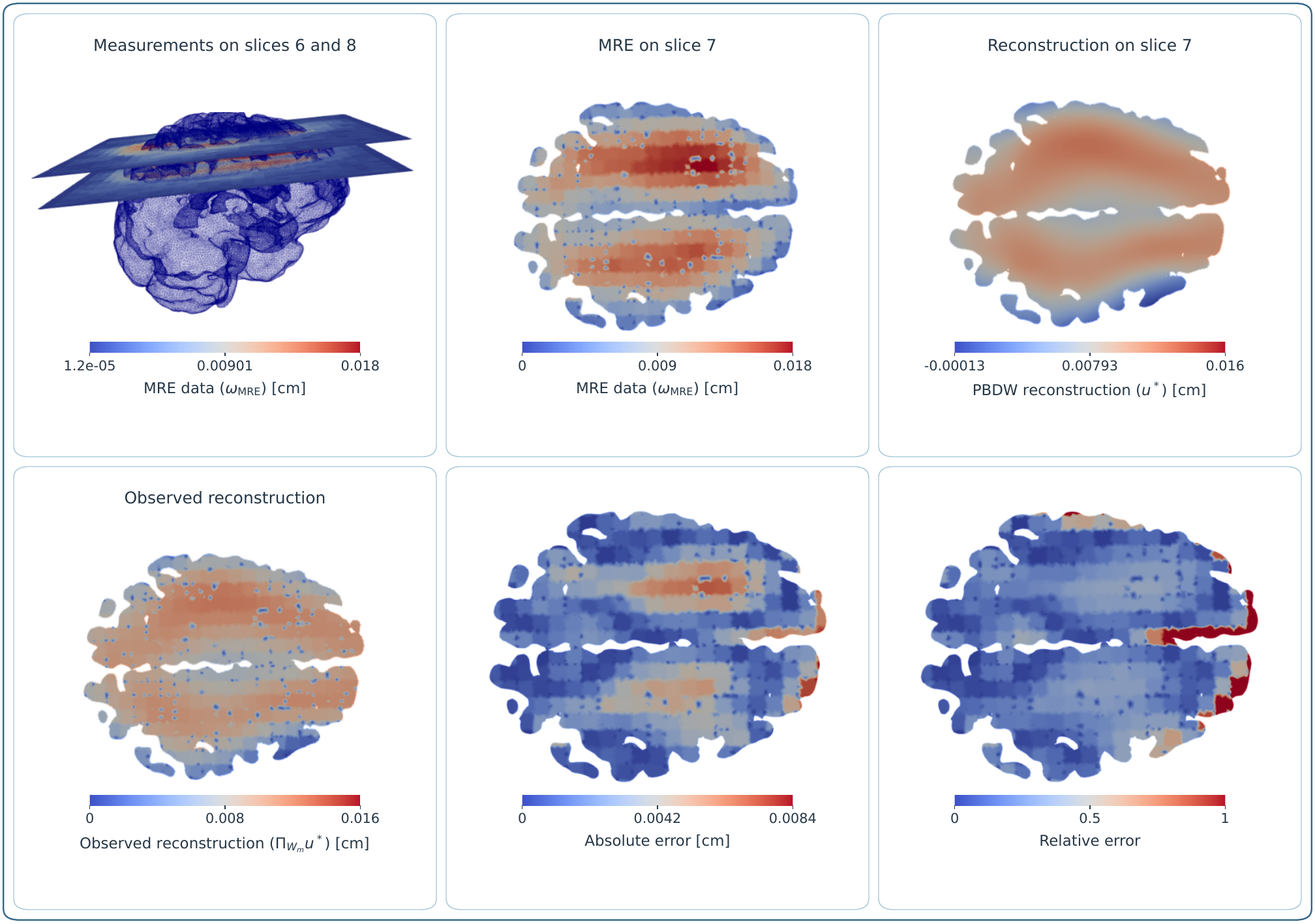}
    \caption{Interpolation test using measurements from slices 6 and 8 for the first volunteer.}
    \label{fig:experimental-four-68}
\end{figure}

\textbf{Reconstruction from multiple slices:} To evaluate the quality of the reconstruction on the whole domain, we test the data assimilation pipeline as follows. Slices 6 and 8 are used as measurements to reconstruct the full three-dimensional field. Then, the reconstructed solution is evaluated on slice 7 and compared with the available measurements.
The results for the first volunteer are provided in Figure \ref{fig:experimental-four-68},
showing that the PBDW captures the main features of the displacement field on the
unseen slice. The large error in the frontal part of the brain (right side in Figure \ref{fig:experimental-four-68}) might be explained by artifacts during the
acquisition procedure.

\begin{figure}
    \centering
    \includegraphics[width=0.9\linewidth,height=0.78\textheight,keepaspectratio]{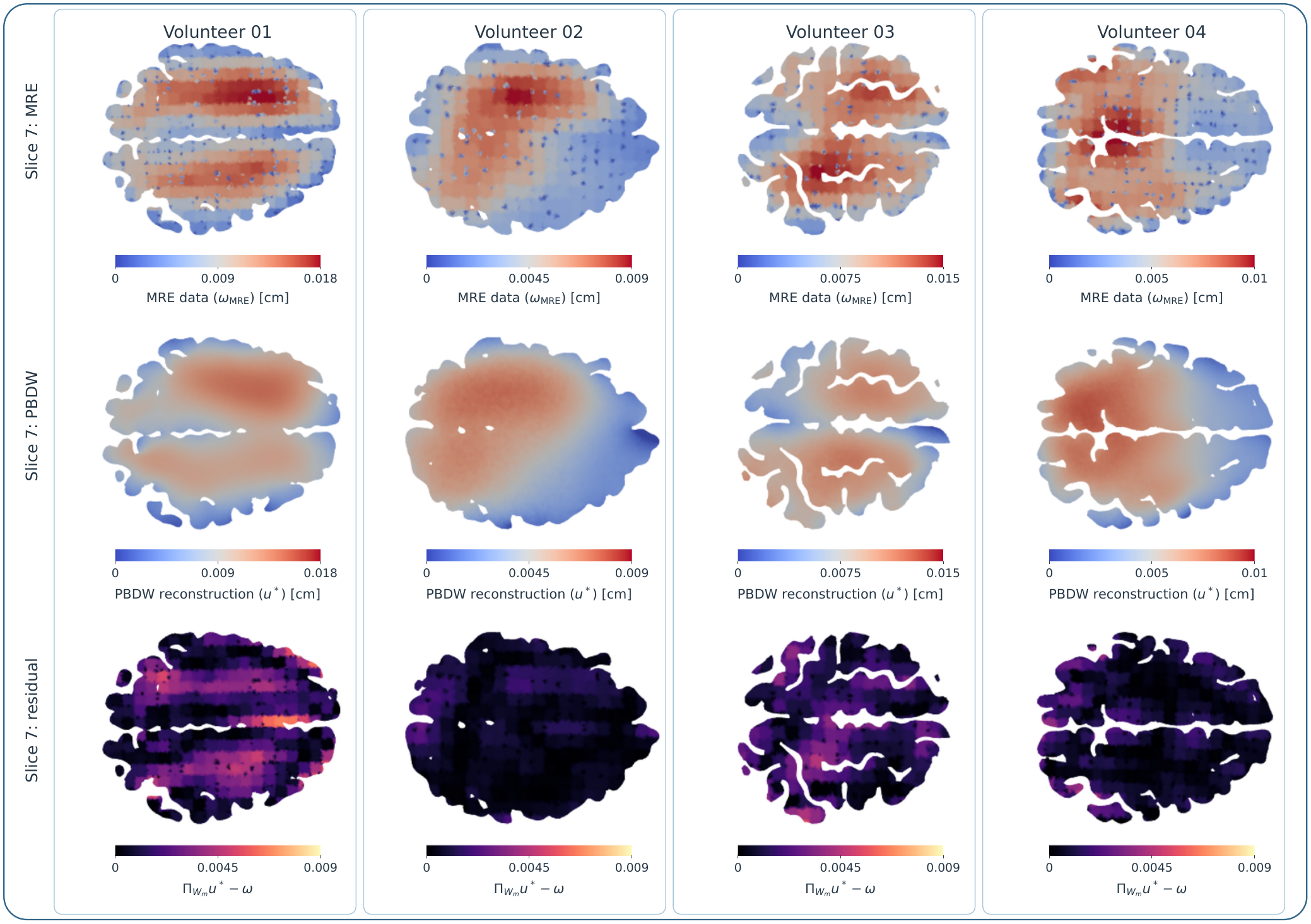}
    \caption{PBDW reconstruction from slices 6 and 8 evaluated on slice 7 for all four volunteers. Top: original measurements. Middle: high-resolution reconstruction. Bottom: difference between the reconstructed and measured displacements.%
    }
    \label{fig:experimental-IC}
\end{figure}

In Figure~\ref{fig:experimental-IC}, we observe reconstruction results for four volunteers.
Although the reconstructions are based on a very limited amount of data, PBDW captures the main features of the measured displacement fields in all cases, including the distinct MRE wave patterns, even when extrapolating beyond the image acquisition region. Displacement differences, evaluated at the voxel resolution of the observations, are below 15\% on average. The measurements should not, however, be treated as an error-free reference field, because they contain measurement noise. As noted above, the PBDW reconstruction provides a smooth, physically consistent extension of the observed data to the rest of the domain.

\section{Conclusions and outlook}
\label{sec:conclusions}

This work presents a physics-informed data assimilation framework for reconstructing three-dimensional brain displacement fields from sparse and low-resolution MRE measurements on selected brain slices.
The framework is based on PBDW and uses an underlying poroviscoelastic tissue model in the frequency domain to construct the reduced-order space. We use a hybrid approach, in which the reduced-order space combines PCA modes, computed from a singular value decomposition of numerical solution snapshots, and measurement-dependent modes computed via an orthogonal matching pursuit (OMP) method, included based on their observability and relevance with respect to the available observations.
The resulting formulation requires an extensive training phase in which the solution manifold is sampled over the parameters of the underlying model (mechanical properties, tissue permeability, and excitation frequency). Once this stage is completed, the approach enables physically coherent reconstructions in real time with low computational cost.

\begin{figure}[!htbp]
    \centering
    \includegraphics[width=.24\linewidth,trim=1.5cm 0cm 1.5cm 0cm,clip=true]{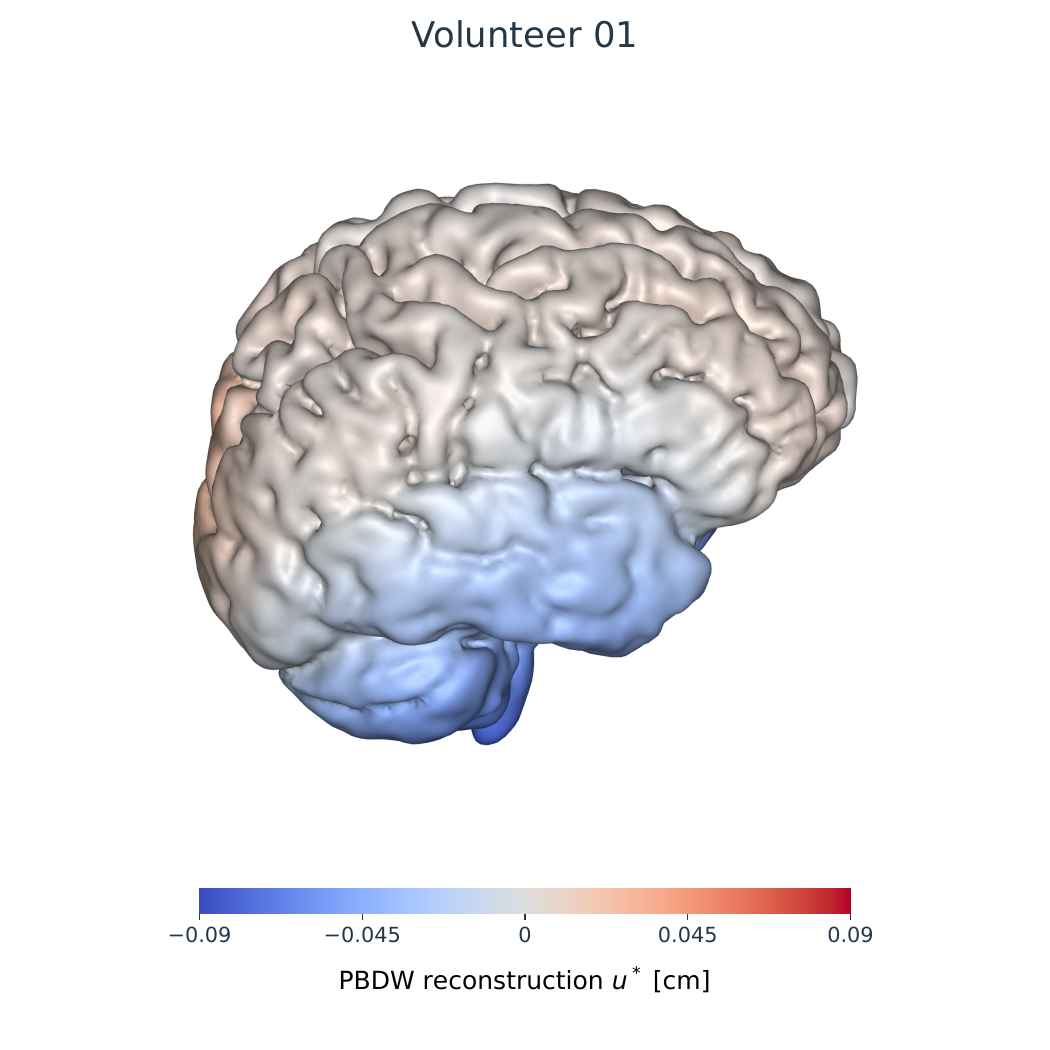}
    \includegraphics[width=.24\linewidth,trim=1.5cm 0cm 1.5cm 0cm,clip=true]{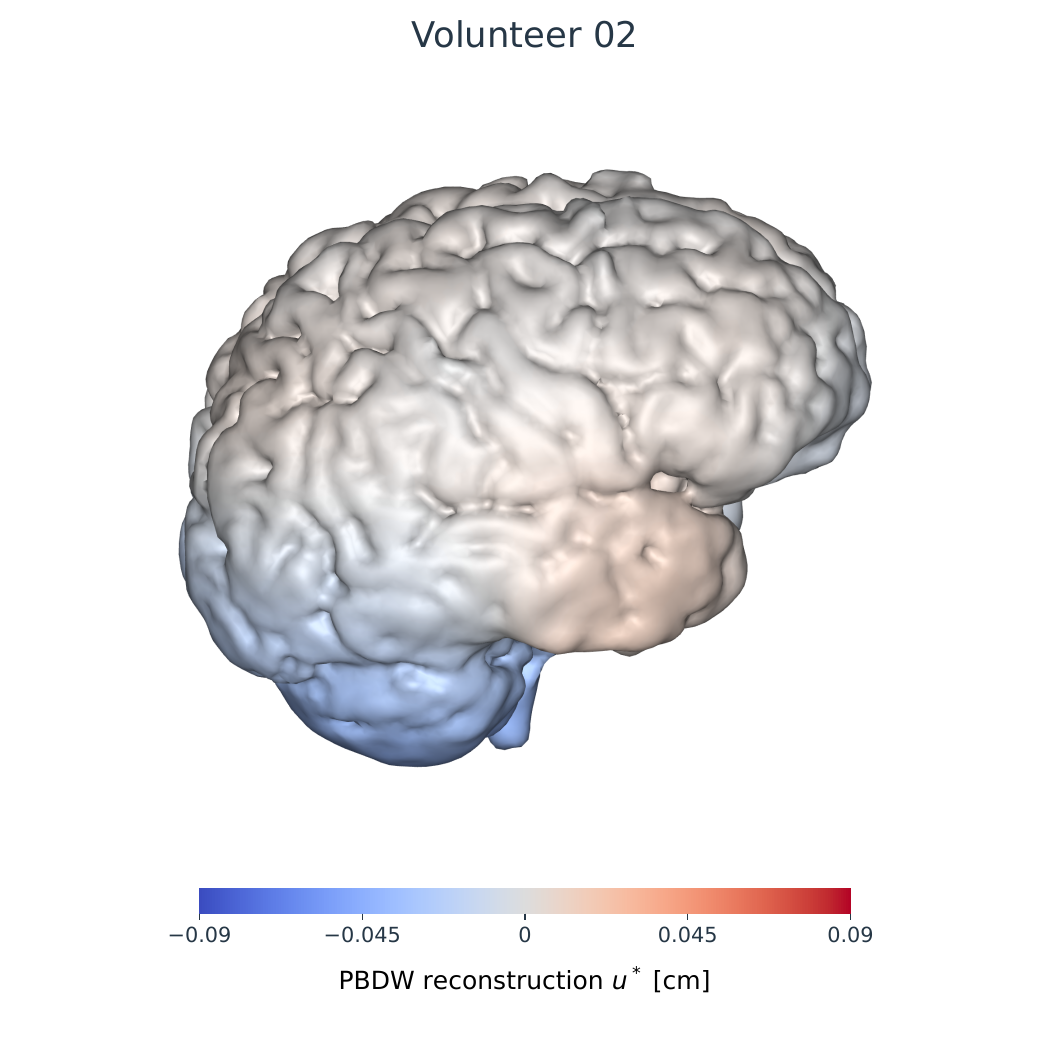}
    \includegraphics[width=.24\linewidth,trim=1.5cm 0cm 1.5cm 0cm,clip=true]{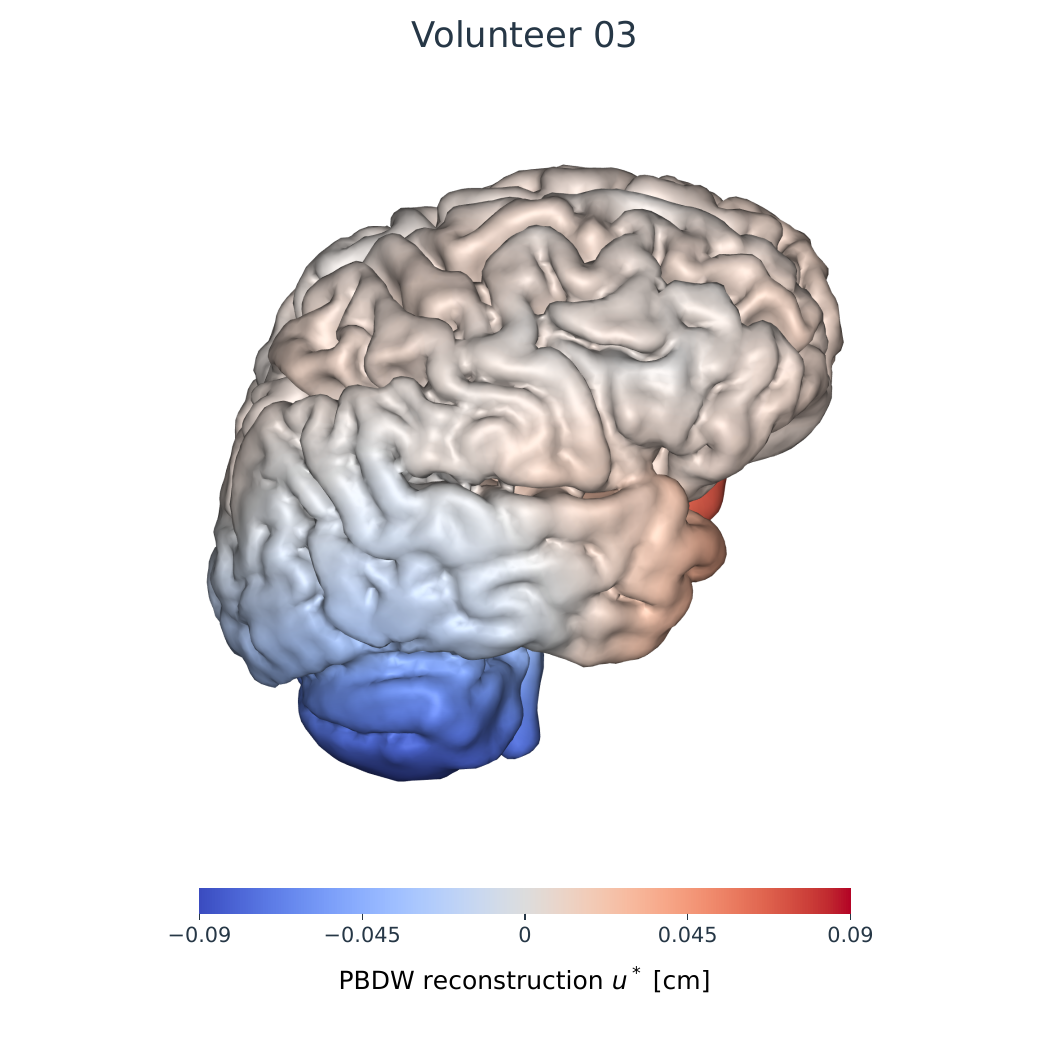}
    \includegraphics[width=.24\linewidth,trim=1.5cm 0cm 1.5cm 0cm,clip=true]{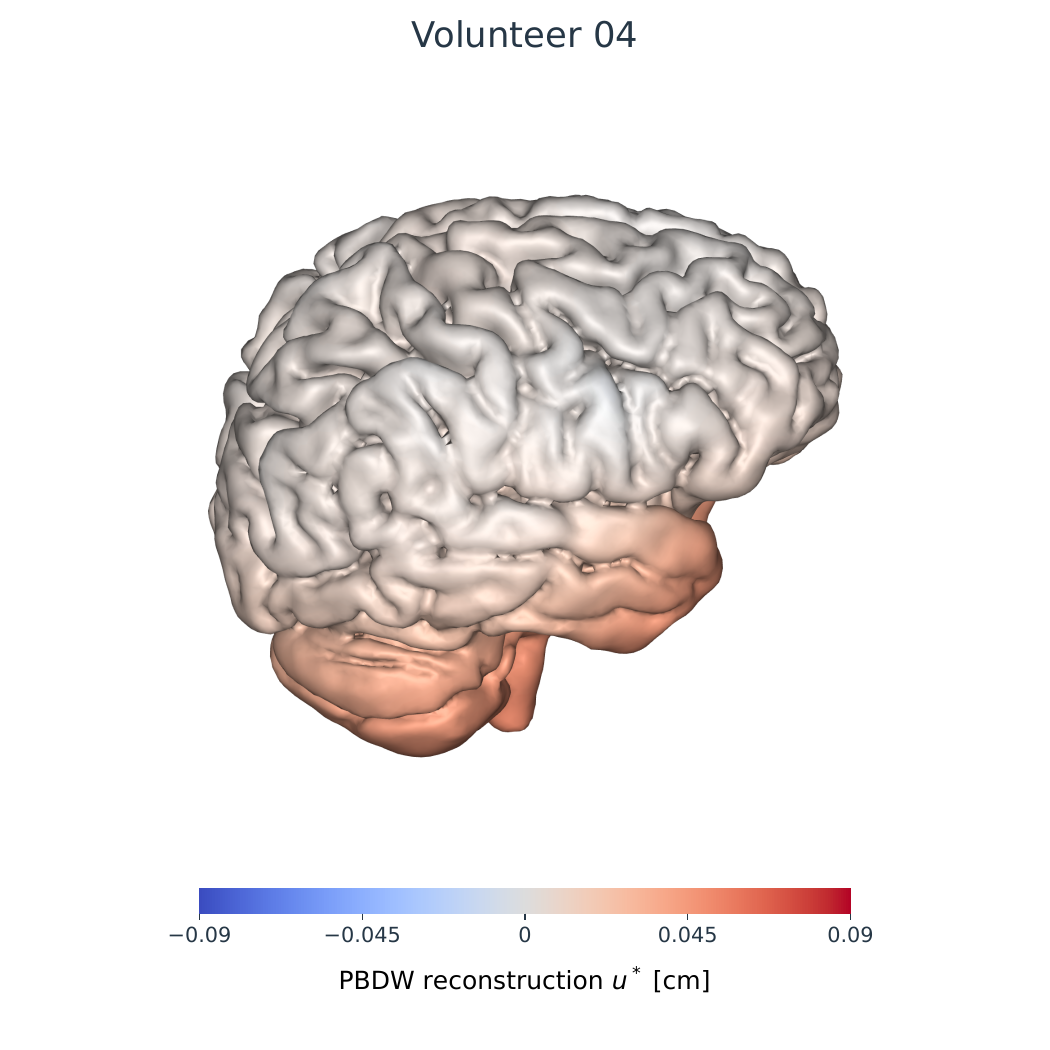}\\
    \includegraphics[width=.24\linewidth,trim=1.5cm 0cm 1.5cm 1cm,clip=true]{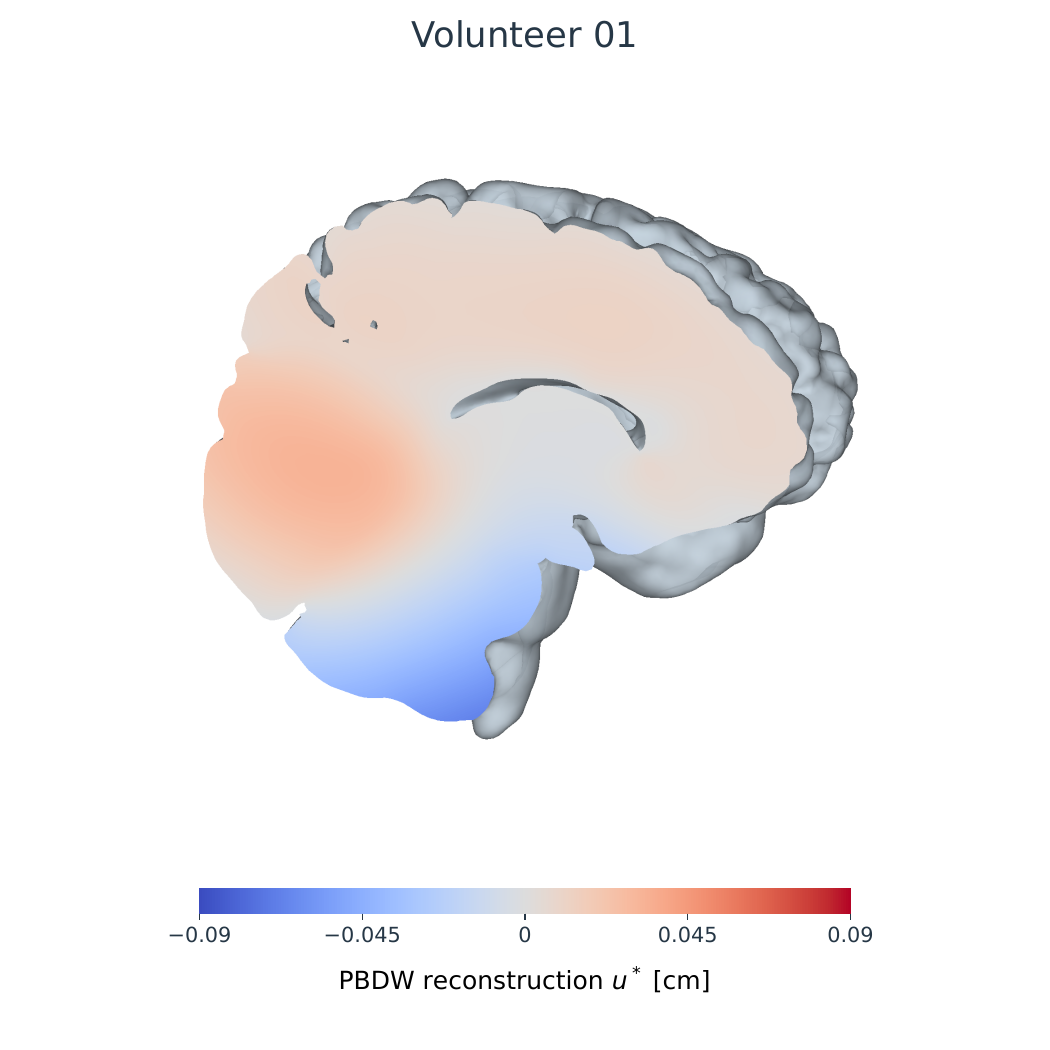}
        \includegraphics[width=.24\linewidth,trim=1.5cm 0cm 1.5cm 1cm,clip=true]{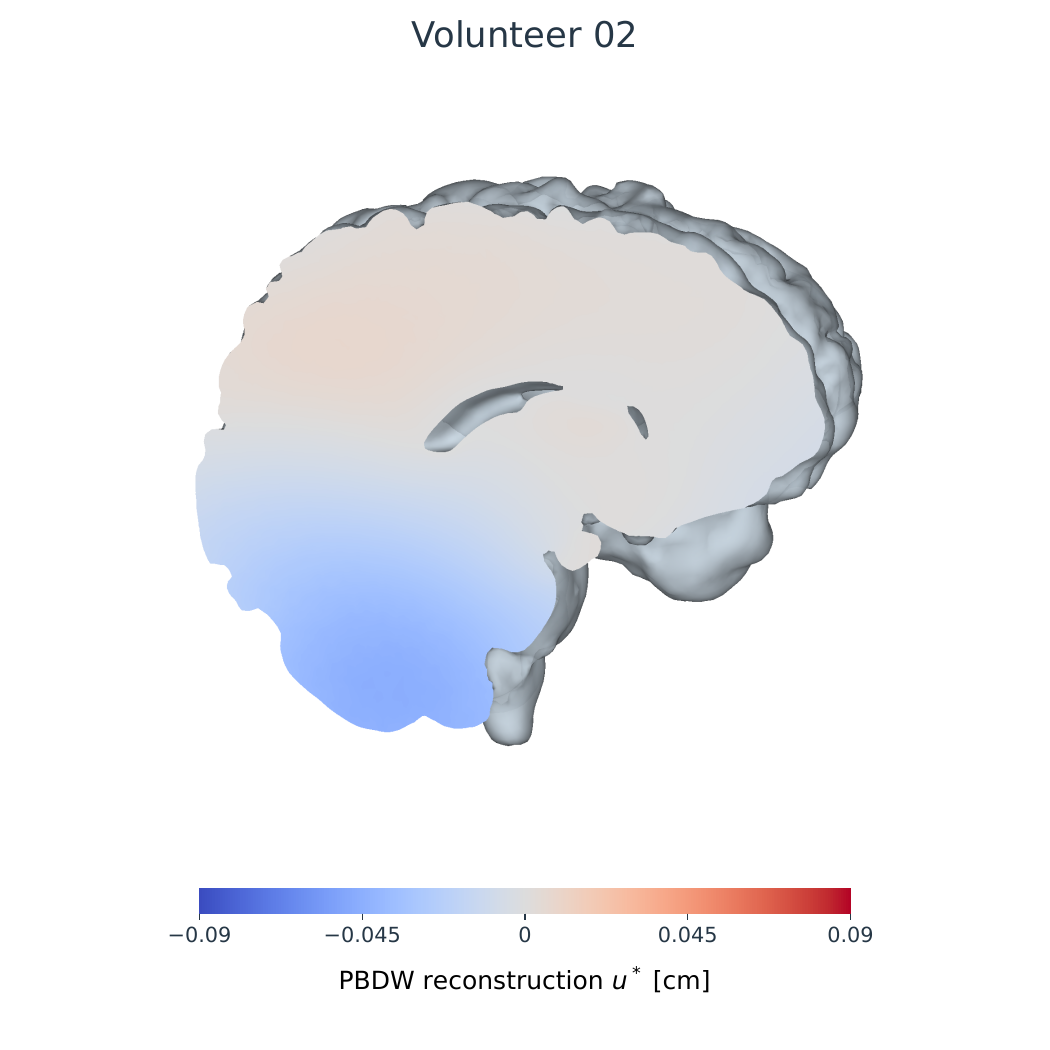}
            \includegraphics[width=.24\linewidth,trim=1.5cm 0cm 1.5cm 1cm,clip=true]{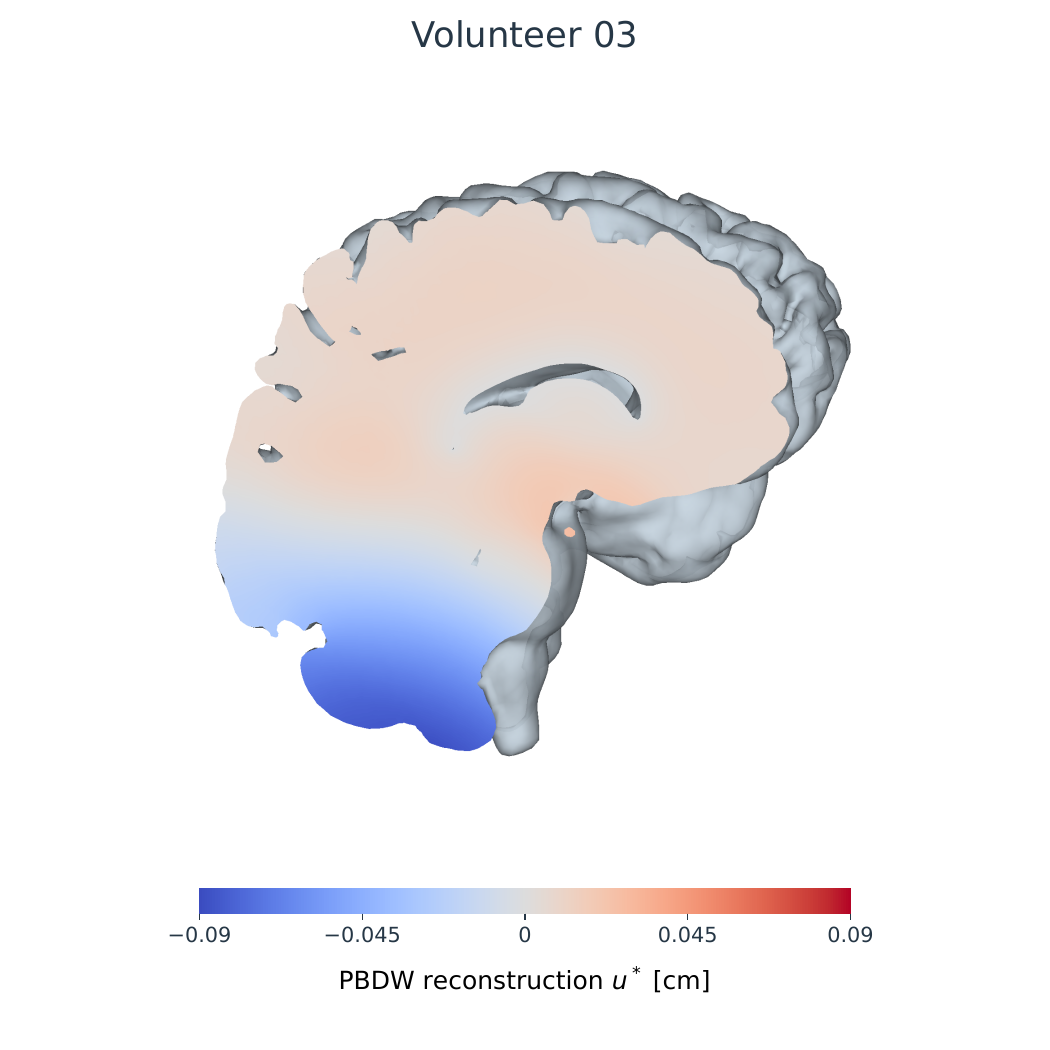}
            \includegraphics[width=.24\linewidth,trim=1.5cm 0cm 1.5cm 1cm,clip=true]{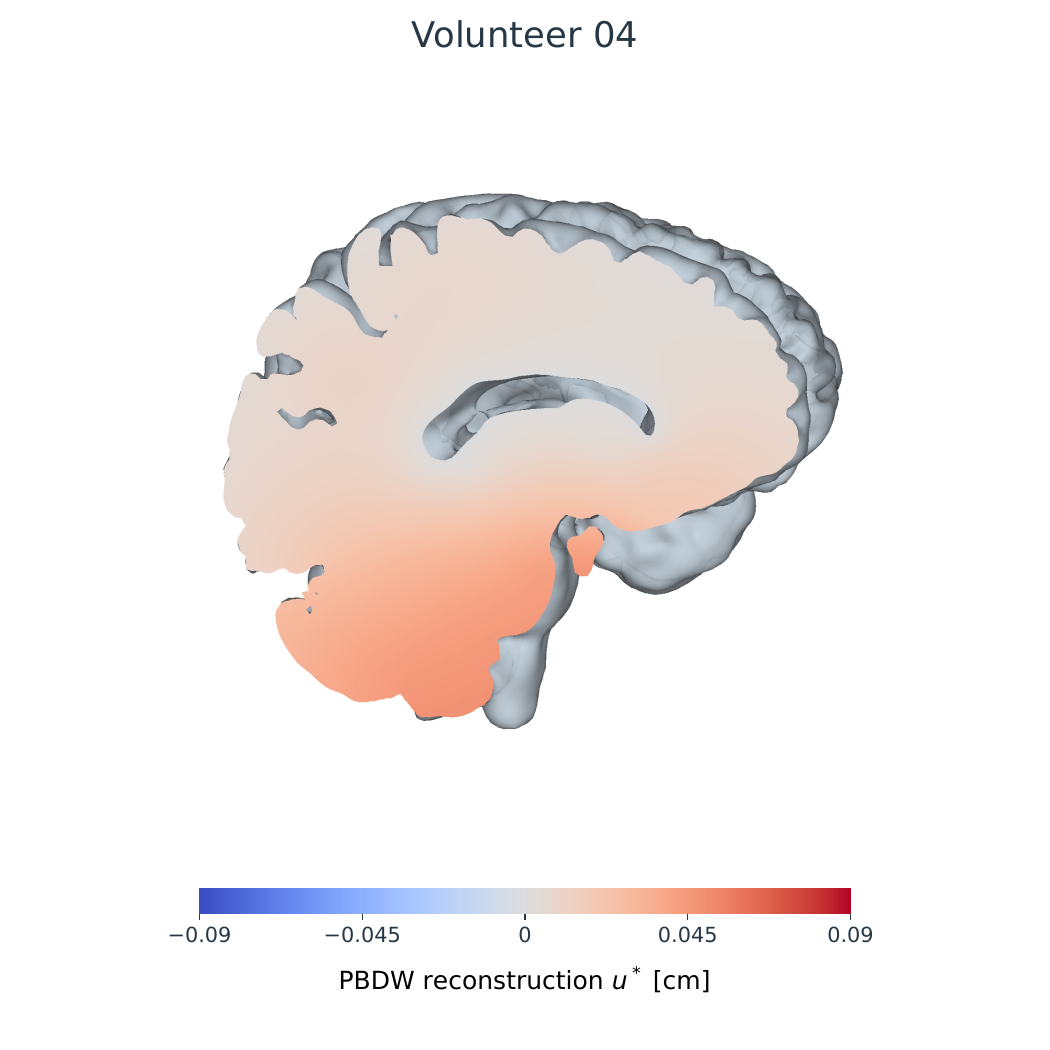}
    \caption{Whole-brain reconstruction from measurements on slices 6 and 8 for the four volunteers. Top: outer-surface views. Bottom: sagittal cutaways.}
    \label{fig:experimental-GTC}
\end{figure}

We first validated the procedure using synthetic measurements generated from numerical solutions of the model equation. The results show that the method can accurately recover and extrapolate full brain displacement fields from displacement data on single slices, with global relative errors below 0.4\% in all evaluated configurations.
Next, we considered the application to in vivo displacement data acquired from four volunteers using MRE. The results showed that the framework can be used to numerically increase the resolution of data on given slices, as well as to extend localized observations throughout the three-dimensional brain domain.
Potential applications include using numerical reconstruction to reduce acquisition time through reduced sampling in frequency space and as a preprocessing step for inverse problems that require a smooth three-dimensional displacement field, such as pressure estimation.
The results also confirmed that reconstruction quality strongly depends  on the observability of the acquisition region. The proposed data-driven enrichment of the PCA reduced-order model improved the agreement with measurements. At the same time, the slice-withholding experiments indicated that excessive enrichment can lead to overfitting.
These findings support reduced-order variational data assimilation as a promising strategy for improving the overall quality of acquired images.
These properties make it possible to increase the resolution of acquired data, or, conversely, to shorten the required duration of examination protocols while retaining mechanically meaningful volumetric information.

Our numerical results also show that the largest discrepancies are concentrated near tissue boundaries. This suggests that future work should focus on incorporating spatially heterogeneous mechanical properties, more realistic interactions with the skull and cerebrospinal fluid, and boundary conditions that better reflect the experimental setting.

The physical model is limited to a linear poroviscoelastic description in the frequency domain, with a linearly decreasing surface excitation that mimics the effect of the MRE actuators. The use of more general nonlinear models and of more accurate and patient-specific boundary conditions will be the subject of future research.
To establish the method as a clinically and preclinically relevant tool for non-invasive diagnosis using MRE data, future research will also include validation in larger clinical cohorts, the investigation of optimal slice-placement strategies, and extension to pressure reconstruction.

\section*{Acknowledgments} The authors used ChatGPT (Astra medium) to improve the layout of the figures and edit the manuscript for grammar. The authors reviewed and edited the output and take full responsibility for the content of this work.


\end{document}